\documentclass[aps, prd, superscriptaddress, 10pt, nofootinbib
]{revtex4-2}

\usepackage[english]{babel}
\usepackage[T1]{fontenc}

\usepackage{comment}
\usepackage{float} 
\usepackage{graphicx} 
\usepackage{standalone}

\usepackage{amsmath}
\usepackage{amssymb}
\usepackage{mathtools}
\usepackage{mleftright} 
\usepackage{simpler-wick} 
\usepackage{slashed} 
    \makeatletter
    \newcommand{\myslashed}[1]{%
        \mathord{\ooalign{$\m@th#1$\cr\hidewidth$\m@th/$\hidewidth\cr}}%
    }
    \makeatother

\usepackage{pgfplots}
\usepgfplotslibrary{patchplots}
\pgfplotsset{compat = 1.18}
\usepackage[compat = 1.1.0]{tikz-feynman} 
\usetikzlibrary{calc, positioning, shapes}
\usetikzlibrary{arrows.meta, backgrounds, fit, decorations.markings, decorations.pathreplacing, matrix, positioning}

\usepackage[dvipsnames]{xcolor} 

\usepackage{url}
\usepackage{hyperref}

\allowdisplaybreaks
\colorlet{TextColor}{black}
\colorlet{BackgroundColor}{white}

\begin{document}

\title{A study on the scale evolution of transition distribution amplitudes}

\author{Barbara Pasquini}
\thanks{Electronic address: \href{mailto:barbara.pasquini@unipv.it}{barbara.pasquini@unipv.it}}
\affiliation{Dipartimento di Fisica "A. Volta", Università degli Studi di Pavia, I-27100 Pavia, Italy}
\affiliation{Istituto Nazionale di Fisica Nucleare, Sezione di Pavia, I-27100 Pavia, Italy}

\author{Simone Rodini}
\thanks{Electronic address: \href{mailto:simone.rodini@unipv.it}{simone.rodini@unipv.it}}
\affiliation{Dipartimento di Fisica "A. Volta", Università degli Studi di Pavia, I-27100 Pavia, Italy}
\affiliation{Istituto Nazionale di Fisica Nucleare, Sezione di Pavia, I-27100 Pavia, Italy}

\author{Andrea Schiavi}
\thanks{Electronic address: \href{mailto:andrea.schiavi01@universitadipavia.it}{andrea.schiavi01@universitadipavia.it}}
\affiliation{Dipartimento di Fisica "A. Volta", Università degli Studi di Pavia, I-27100 Pavia, Italy}
\affiliation{Istituto Nazionale di Fisica Nucleare, Sezione di Pavia, I-27100 Pavia, Italy}

\author{Arianna Vercesi}
\thanks{Electronic address: \href{mailto:arianna.vercesi01@universitadipavia.it}{arianna.vercesi01@universitadipavia.it}}
\affiliation{Dipartimento di Fisica "A. Volta", Università degli Studi di Pavia, I-27100 Pavia, Italy}
\affiliation{Istituto Nazionale di Fisica Nucleare, Sezione di Pavia, I-27100 Pavia, Italy}

\date{\today}

\begin{abstract}

Transition distribution amplitudes (TDAs) are nonperturbative partonic distributions that encode hadron--hadron or hadron--photon transitions. They enter the collinearly factorized description of hard exclusive reactions in the backward kinematics, such as backward meson electroproduction and backward deeply virtual Compton scattering. Baryonic TDAs, most notably proton-to-pion and proton-to-photon TDAs, are of twist three at leading order and have a nontrivial support structure shaped by a skewness parameter, making the implementation of their scale evolution a challenging problem. We address this issue by expanding the TDAs in a basis of orthonormal polynomials, which maps the scale evolution to the coefficients of the expansion and reformulates the problem into finding a suitable basis. To illustrate our method, we apply the evolution equations to a simplified toy model to test the potential impact of evolution on the shape of the distributions.

\end{abstract}

\maketitle

\section{Introduction}
\label{sec:intro}

To explore the internal structure of a hadron, a variety of nonpertubative partonic distributions can be analyzed for complementary information. Baryonic Transition Distribution Amplitudes (TDAs) are constructed from matrix elements of a multilocal operator between a baryon state and a meson or a photon state~\cite{Pire:2021hbl}. The simplest operator allowing such a transition represents a three-quark color singlet, therefore baryonic TDAs have a minimum twist of three. Analogously to Generalized Parton Distributions (GPDs), TDAs are collinear objects with an impact-parameter-space representation, which reveals that they encode spatial information on the distribution of two-quark clusters within the baryon~\cite{Pire:2019nwa}. Moreover, TDAs enter the factorized description of high-energy exclusive reactions in the backward scattering region~\cite{Pire:2021hbl, Pire:2022fbi}, much like GPDs do for the forward scattering region. Although backward exclusive processes have only recently become the subject of experimental analysis, preliminary results support the factorized description in terms of TDAs~\cite{CLAS:2017rgp, JeffersonLabFp:2019gpp, CLAS:2020yqf}. A dedicated experimental program has been approved at Jefferson Lab for the near future~\cite{Li:2020nsk}, in parallel with ongoing feasibility studies for the upcoming Electron-Ion Collider (EIC)~\cite{AbdulKhalek:2021gbh}.

Several theoretical models of TDAs have been developed. Initial calculations used soft-pion theorems to relate proton-to-pion TDAs to nucleon distribution amplitudes (DAs) near the threshold region~\cite{Lansberg:2007ec}. This approach was later extended to the full kinematic support, using double-distribution spectral representations constrained by soft-pion boundary conditions~\cite{Pire:2010if, Pire:2011xv}. The microscopic understanding of TDAs was further advanced through light-front constituent quark models, applied to proton-to-pion TDAs~\cite{Pasquini:2009ki} and, more recently, to photon-to-proton TDAs~\cite{Pasquini:2024qxn}. Effective chiral models have also provided fundamental insights into the nonperturbative dynamics of meson-to-photon TDAs, within the local Nambu-Jona-Lasinio (NJL) framework~\cite{Courtoy:2007vy} and by extending the analysis to a covariant nonlocal chiral quark model~\cite{Kotko:2009ij}. Furthermore, phenomenological estimates based on various parametrizations, spectral representations, and simple physical ansatz have been used to model cross sections and asymmetries for backward meson electroproduction, backward deeply-virtual Compton scattering (DVCS), and proton-antiproton annihilation into lepton pairs associated with a meson~\cite{Lansberg:2012ha, Pire:2025wbf}.

To meaningfully compare any theoretical model against experimental data, we need to consider the scale evolution of TDAs. In principle, the renormalization theory for twist-three operators is well established~\cite{Bukhvostov:1985rn, Braun:2009mi} and can be directly applied to the case of TDAs~\cite{Pire:2005ax}. In practice, the involved integro-differential evolution equations must be solved numerically, and this poses significant computational challenges. Because of the high-dimensionality of the problem, achieving sufficient numerical accuracy rapidly becomes computationally demanding. Only recently an efficient approach for the scale evolution of quark-gluon-quark and three-gluon distributions has been developed~\cite{Rodini:2024usc}, but it cannot be directly applied to TDAs. Since their kinematic support depends on a skewness parameter, with regular shapes only in the limiting cases, there is no obvious way to discretize it for efficient interpolation. We bypass this difficulty by mapping the evolution to the coefficients of an expansion in a basis of orthonormal polynomials. Despite limitations in the computational time and achievable accuracy, finding a suitable polynomial basis for a given TDA model is a straightforward task. Since available experimental data is still too limited to constrain realistic TDA parameterizations, we test our approach on a toy model designed to show all the key effects of the scale evolution. Such an analysis has not been done before, yet it is an essential step since experience with other partonic distributions shows that the effects of evolution play a dominant role at typical experimental scales.

The paper is organized as follows. In Sec.~\ref{sec:tda_defs_and_support}, we define the TDAs, focusing on the autonomously evolving amplitudes of definite helicity, and give a detailed analysis of their support in subsection~\ref{subsec:tda_supp}. In Sec.~\ref{sec:tda_scale_evo}, we illustrate the evolution equations, and present our strategy for their numerical implementation in subsection~\ref{subsec:tda_num_evo_strat}. We test the effects of the fully-implemented evolution using a toy model in subsection~\ref{subsec:tda_evo_eg}, and we summarize our conclusions in Sec.~\ref{sec:conclusions}. We include in Appendix~\ref{sec:tda_evo_kernel_matrix_integrals} the explicit expressions of all the integrals that determine the evolution, written in a form ready for direct algorithmic implementation.

\section{Definition and support structure of TDAs}
\label{sec:tda_defs_and_support}

\subsection{Definition of TDAs}
\label{subsec:tda_defs}

Transition distribution amplitudes are hadronic matrix elements of a multilocal operator characterized by the exchange of one unit of baryon number between the initial and final states. For definiteness, we consider a nucleon transitioning into a pion and focus on the case of the proton-to-neutral-pion TDAs. We map the initial state to the final one by introducing the three-quark up-up-down operator, i.e.,
\begin{equation}
\hat{ \mathcal{ O } }^{ u u d }_{ \alpha \beta \rho } (z_{ 1 } n, z_{ 2 } n, z_{ 3 } n) = \varepsilon^{ c_{ 1 } c_{ 2 } c_ { 3 } } \, \mathcal{ W }_{c_{ 1 } c_{ 1 }' } \! \left[ z_{ 0 }, z_{ 1 } \right] u_ { \alpha }^{ c_ { 1 }' } \! \left( z_{ 1 } n \right) \, \mathcal{ W }_{ c_{ 2 } c_{ 2 }' } \! \left[ z_{ 0 }, z_{ 2 } \right] u_{ \beta }^{ c_{ 2 }' } \! \left( z_{ 2 } n \right) \, \mathcal{ W }_{ c_{ 3 } c_{ 3  }' } \! \left[ z_{ 0 }, z_{ 3 } \right] d_{ \rho }^{ c_{ 3 }' } \! \left( z_{ 3 } n \right) \! ,
\label{eq:uud_operator}
\end{equation}
where $ u $ and $ d $ are the quark field for up and down flavor, respectively. Repeated indices are summed implicitly according to the Einstein convention, with $ \alpha, \beta , \rho $ being Dirac indices and $ c_{ k }, c_{ k }' $ ($ k = 1, 2, 3 $)  being color indices. We decompose a generic four-vector $ a = \left( a^{ + }, a^{ - }, \vec{ a }_{ \perp } \right) $ in terms of two lightlike vectors $ \bar{ n }, n $ and a transverse part $ a_{ \perp } = \left( 0, 0, \vec{ a }_{ \perp } \right) $ such that
\begin{equation}
\bar{ n }^{ 2 } = 0 = n^{ 2 } , \quad \bar{ n }  n = 1, \quad a_{ \perp }^{ 2 } \leq 0, \quad \bar{ n } a_{ \perp } = 0 = n  a_{ \perp }, \quad \bar{ n } a = a^{ - }, \quad n a = a^{ + }.
\label{eq:sudakov_decomposition}
\end{equation}
The color charges are connected by the Wilson lines $ \mathcal{ W }_{ c_{ k } c_{ k }' } $ and contracted with the totally antisymmetric Levi-Civita tensor $ \varepsilon^{ c_{ 1 } c_{ 2 } c_ { 3 } } $ to guarantee that the resulting operator (\ref{eq:uud_operator}) transforms as a color singlet under local $ \text{SU} \! \left( 3 \right) $ gauge transformations. The lightlike Wilson lines are defined as
\begin{align}
\mathcal{ W }_{ c_{ k } c_{ k }' } \! \left[ z_{ 0 }, z_{ k } \right]  = \mathcal{ P } \exp \left( i g \int_{ z_{ k } }^{ z_{ 0 } } \! dz \, n A_{ a } \! \left( z n \right) t^{ a }_{ c_{ k } c_{ k }' } \right) \! ,
\label{eq:Wilson_line_def}
\end{align}
where $ \mathcal{ P } $ is the path-ordering operator, $ g $ is the strong coupling constant, and $ t^{ a } = \lambda^{ a } / 2 $ ($ a = 1, 2, ..., 8 $) with $ \lambda^{ a } $ the Gell-Mann matrices that generate the fundamental representation of $ \text{SU} \! \left( 3 \right) $. The field $ A $ is the gluon operator, and we use the freedom in fixing the gauge to choose the light-cone condition
\begin{equation}
n A = A^{ + } = 0,
\label{eq:lc_gauge}
\end{equation}
which reduces the Wilson lines to identity matrices, simplifying the operator~\eqref{eq:uud_operator} to
\begin{equation}
\hat{ \mathcal{ O } }^{ u u d }_{ \alpha \beta \rho } \! \left( z_{ 1 } n, z_{ 2 } n, z_{ 3 } n \right) = \varepsilon_{ c_{ 1 } c_{ 2 } c_{ 3 } } \, u_{ \alpha }^{ c_{ 1 } } \! \left( z_{ 1 } n \right)  u_{ \beta }^{ c_{ 2 } } \! \left(z_{ 2 } n \right)  d_{ \rho }^{ c_{ 3 } } \! \left( z_{ 3 } n \right) \! .
\label{eq:uud_operator_LCgauge}
\end{equation}

\begin{figure}[ht]
\centering
\includegraphics{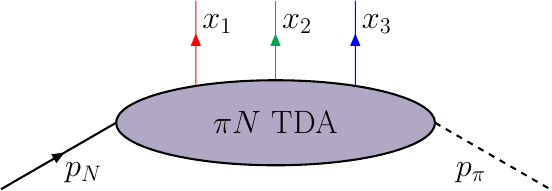}
\caption{Schematic representation of the nucleon-to-pion ($ \pi N $) TDAs, where $ p_{ N } $ is the momentum of the incoming nucleon, $ p_{ \pi } $ is the momentum of the outgoing pion, and $ x_{ 1 }, x_{ 2 }, x_{ 3 } $ are the momentum fractions of the average nucleon-pion longitudinal momentum carried by the exchanged partons.}
\label{fig:tda_sketch}
\end{figure}

Consider a proton state $ \lvert N^{ p } \! \left( p_{ N }, S_{ N } \right) \rangle $ of momentum $ p_{ N } $ and spin $ S_{ N } $, and a neutral pion state $ \lvert \pi^{ 0 } \! \left( p_{ \pi } \right) \rangle $ of momentum $ p_{ \pi } $. The light-cone operator~\eqref{eq:uud_operator_LCgauge} connects the former to the latter by exchanging a total of three partons. The Fourier transform of this matrix element can be expanded in a basis of independent Dirac structures, with the TDAs defined as the expansion coefficients. Adapting the conventions detailed in Ref.~\cite{Pire:2021hbl} to our conventions for the decomposition~(\ref{eq:sudakov_decomposition}), we have
\begin{alignat}{1}
& \left( n P \right)^{ 3 } \int \! \frac{ d z_{ 1 } }{ 2 \pi } \int \! \frac{ d z_{ 2 } }{ 2 \pi } \int \! \frac{ d z_{ 3 } }{ 2 \pi } \, e^{ i \sum_{ j = 1 }^{ 3 } z_{ j } x_{ j } \left( n P \right) } \langle \pi^{ 0 } \! \left( p_{ \pi } \right) \rvert \hat{ \mathcal{ O } }^{ u u d }_{ \alpha \beta \rho} \! \left( z_{ 1 } n, z_{ 2 } n, z_{ 3 } n \right) \lvert N^{ p } \! \left( p_{ N }, S_{ N } \right) \rangle \nonumber \\
  ={}
& \left( \sum_{ l = 1, 2 } v^{ l }_{ \alpha \beta , \rho } V_{ l } \! \left( x_{ 1 }, x_{ 2 }, x_{ 3 }, \xi ,\Delta^{ 2 } ; \mu \right) + \sum_{ l = 1, 2 } a^{ l }_{ \alpha \beta , \rho } A_{ l } \! \left( x_{ 1 }, x_{ 2 }, x_{ 3 }, \xi ,\Delta^{ 2 } ; \mu \right) + \sum_{ l = 1, 2, 3, 4 } t^{ l }_{ \alpha \beta , \rho } T_{ l } \! \left( x_{ 1 }, x_{ 2 }, x_{ 3 }, \xi ,\Delta^{ 2 } ; \mu \right) \right) \nonumber \\
& \times i \frac{ f_{ N } }{ f_{ \pi } } \delta \! \left( x_{ 1 } + x_{ 2 } + x_{ 3 } - 2 \xi \right) \! ,
\label{eq:tda_def}
\end{alignat}
where $ f_{ \pi } =  93 \, \text{MeV} $ is the pion decay constant, and $ f_{ N } = 5.0 \times 10^{ - 3 } \, \text{GeV}^{ 2 } $ determines the value of the nucleon wavefunction at the origin~\cite{Chernyak:1984bm}. The amplitudes $ V_{ 1, 2 }, A_{ 1, 2 }, T_{ 1, 2, 3, 4} $ are the proton-to-neutral-pion TDAs, and they depend on the momentum fractions $ x_{ j } $ carried by the partons relative to the longitudinal component $ n P = P^{ + } $ of the average momentum of the nucleon--pion pair. The longitudinal momentum fractions must add up to the total exchanged longitudinal momentum, which is parametrized by the skewness $ \xi \in \left[ 0, 1 \right] $. This constraint is enforced by the Dirac delta function in Eq. (\ref{eq:tda_def}), and explicitly is
\begin{equation}
x_{ 1 } + x_{ 2 } + x_{ 3 } = 2 \xi ,
\label{eq:momentum_fracs_constrain}
\end{equation}
with
\begin{equation}
- 1 + \xi \leq x_{ j } \leq 1 + \xi , \quad j = 1, 2, 3.
\label{eq:x_limits}
\end{equation}
The TDAs also depend on the momentum difference $ \Delta $ between the initial and final states, as well as on the renormalization scale $ \mu $. The explicit expressions of the kinematical variables are
\begin{alignat}{1}
  P
& = \frac{ p_{ N } + p_{ \pi } }{2},
\label{eq:average_momentum} \\
  \Delta
& = p_{ \pi } - p_{ N } ,
\label{eq:momentum_transfer} \\
 \xi
& = -\frac{ n \Delta }{2 n P } = - \frac{ \Delta^{ + } }{ 2 P^{ + } } .
\label{eq:skewness}
\end{alignat}
A schematic representation of the TDAs is given in Fig.~\ref{fig:tda_sketch}. Depending on the sign of the corresponding longitudinal momentum fraction, we can interpret a vertical fermion line either as an emitted quark or an absorbed antiquark, and we will analyze each case in Sec.~\ref{subsec:tda_supp}.

Adapting Ref.~\cite{Lansberg:2007ec}, the Dirac structures $ v^{ l }_{ \alpha \beta , \rho }, a^{ l }_{ \alpha \beta , \rho }, t^{ l }_{ \alpha \beta , \rho } $ in Eq.~\eqref{eq:tda_def} are given by
\begin{alignat}{2}
  v^{ 1 }_{ \alpha \beta , \rho }
& = P^{ + } \left( \myslashed{ \bar{ n } } C \right)_{ \alpha \beta } \left( U^{ + } \right)_{ \rho },
& \quad v^{ 2 }_{ \alpha \beta , \rho }
& = \frac{ P^{ + }  }{ m_{ N } } \left( \myslashed{ n } C \right)_{ \alpha \beta } \left( \myslashed{ \Delta }_{ \perp } U^{ + } \right)_{ \rho }, \nonumber \\
  a^{ 1 }_{ \alpha \beta , \rho }
& = P^{ + } \left( \myslashed{ \bar{ n } } \gamma^{ 5 } C \right)_{ \alpha \beta } \left( \gamma^{ 5 } U^{ + } \right)_{ \rho },
& \quad a^{ 2 }_{ \alpha \beta , \rho }
& = \frac{ P^{ + }  }{ m_{ N } } \left( \myslashed{ \bar{ n } } \gamma^{ 5 } C \right)_{ \alpha \beta } \left( \gamma^{ 5 } \myslashed{ \Delta }_{ \perp } U^{ + } \right)_{ \rho }, \nonumber \\
  t^{ 1 }_{ \alpha \beta , \rho }
& = P^{ + } \left( \sigma_{ \bar{ n } \nu } C \right)_{ \alpha \beta } \left( \gamma^{ \nu } U^{ + } \right)_{ \rho },
& \quad t^{ 2 }_{ \alpha \beta , \rho }
& = \frac{ P^{ + }  }{ m_{ N } } \left( \sigma_{ \bar{ n } \Delta_{ \perp } } C \right)_{ \alpha \beta } \left( U^{ + } \right)_{ \rho }, \nonumber \\
  t^{ 3 }_{ \alpha \beta , \rho }
& = \frac{ P^{ + }  }{ m_{ N } } \left( \sigma_{ \bar{ n } \nu } C \right)_{ \alpha \beta } \left( \sigma^{ \nu }_{ \phantom{ \nu } \Delta_{ \perp } } U^{ + } \right)_{ \rho },
& \quad t^{ 4 }_{ \alpha \beta , \rho }
& = \frac{ P^{ + }  }{ m_{ N }^{ 2 } } \left( \sigma_{ \bar{ n } \Delta_{ \perp } } C \right)_{ \alpha \beta } \left( \myslashed{ \Delta }_{ \perp } U^{ + } \right)_{ \rho }.
\label{eq:dirac_structures}
\end{alignat}
In Eqs.~(\ref{eq:dirac_structures}), $ C $ is the charge conjugation matrix, $ U^{ + } = \left( 1 / 2 \right) \myslashed{ \bar{ n } } \slashed{ n } U $ is the good component of the proton spinor $ U $, $ m_{ N } $ is the mass of the proton, and $ \sigma_{ \mu \nu } = \left( 1 / 2 \right) \left[ \gamma_{ \mu } , \gamma_{ \nu } \right] $, with $ \sigma_{ \bar{ n } \Delta_{ \perp } } = \sigma_{ \mu \nu } \bar{ n }^{ \mu } \Delta_{ \perp }^{ \nu } $.

We can combine the TDAs $ V_{ 1, 2 }, A_{ 1, 2 }, T_{ 1, 2, 3, 4} $ into amplitudes of definite helicity for the proton and the exchanged partons. Adapting Ref.~\cite{Pasquini:2009ki} and denoting the helicity amplitudes by $ T^{ \Lambda }_{ \lambda_{ 1 } \lambda_{ 2 } \lambda_{ 3 } }$, where $ \Lambda $ is the helicity of the initial proton and $ \lambda_{ j } $ ($ j = 1, 2, 3 $) are the helicities of the partons, we have
\begin{alignat}{1}
  T^{ \uparrow }_{ \downarrow \uparrow \uparrow }
& = + i 2 \sqrt{ 1 + \xi } \left( P^{ + } \right)^{ \frac{ 3 }{ 2 } } \frac{ f_{ N } }{ f_{ \pi } } \left( \frac{ V_{ 1 } + A_{1 } }{ 2 } \right) \! , \nonumber \\
  T^{ \uparrow }_{ \uparrow \downarrow \uparrow }
& = + i 2 \sqrt{ 1 + \xi } \left( P^{ + } \right)^{ \frac{ 3 }{ 2 } } \frac{ f_{ N } }{ f_{ \pi } } \left( \frac{ V_{ 1 } - A_{ 1 } }{ 2 } \right) \! , \nonumber \\
  T^{ \uparrow }_{ \uparrow \uparrow \downarrow }
& = - i 2 \sqrt{ 1 + \xi } \left( P^{ + } \right)^{ \frac{ 3 }{ 2 } } \frac{ f_{ N } }{ f_{ \pi } } \left( T_{ 1 } + \frac{ \Delta_{ \perp }^{ 2 } }{ 2 m_{ N }^{ 2 } } T_{ 4 } \right) \! , \nonumber \\
  T^{ \uparrow }_{ \uparrow \downarrow \downarrow }
& = - i 2 \sqrt{ 1 + \xi } \left( P^{ + } \right)^{ \frac{ 3 }{ 2 } } \frac{ f_{ N } }{ f_{ \pi } } \frac{ \Delta_{ \perp }^{ 2 } }{ m_{ N } \Delta_{ \perp }^{ - } } \left( \frac{ V_{ 2 } + A_{ 2 } }{ 2 } \right) \! , \nonumber \\
  T^{ \uparrow }_{ \downarrow \uparrow \downarrow }
& = - i 2 \sqrt{ 1 + \xi } \left( P^{ + } \right)^{ \frac{ 3 }{ 2 } } \frac{ f_{ N } }{ f_{ \pi } } \frac{ \Delta_{ \perp }^{ 2 } }{ m_{ N } \Delta_{ \perp }^{ - } } \left( \frac{ V_{ 2 } - A_{ 2 } }{ 2 } \right) \! , \nonumber \\
T^{ \uparrow }_{ \downarrow \downarrow \uparrow }
& = + i 2 \sqrt{ 1 + \xi } \left( P^{ + } \right)^{ \frac{ 3 }{ 2 } } \frac{ f_{ N } }{ f_{ \pi } } \frac{ \Delta_{ \perp }^{ 2 } }{ m_{ N } \Delta_{ \perp }^{ - } } \left( \frac{ T_{ 2 } + T_{ 3 } }{ 2 } \right) \! , \nonumber \\
  T^{ \uparrow }_{ \uparrow \uparrow \uparrow }
& = - i 2 \sqrt{ 1 + \xi } \left( P^{ + } \right)^{ \frac{ 3 }{ 2 } } \frac{ f_{ N } }{ f_{ \pi } } \frac{ \Delta_{ \perp }^{ 2 } }{ m_{ N } \Delta_{ \perp }^{ + } } \left( \frac{ T_{ 2 } - T_{ 3 } }{ 2 } \right) \! , \nonumber \\
  T^{ \uparrow }_{ \downarrow \downarrow \downarrow }
& = - i 2 \sqrt{ 1 + \xi } \left( P^{ + } \right)^{ \frac{ 3 }{ 2 } } \frac{ f_{ N } }{ f_{ \pi } } \frac{ 1 }{ 2 } \! \left( \frac{ \Delta_{ \perp }^{ 2 } }{ m_{ N } \Delta_{ \perp }^{ - } } \right)^{ \! 2 } T_{ 4 } ,
\label{eq:helicity_amplitudes_def}
\end{alignat}
where $ \Delta_{ \perp }^{ \pm } = \Delta_{ \perp }^{ 1 } \pm i \Delta_{ \perp }^{ 2 } $. The helicity amplitudes are a convenient basis to study the scale dependence, since, unlike $ V_{ 1, 2 }, A_{ 1, 2 }, T_{ 1, 2, 3, 4} $, they do not mix under evolution.

\subsection{Support structure of TDAs}
\label{subsec:tda_supp}

\begin{figure}[ht]
\centering
\includegraphics{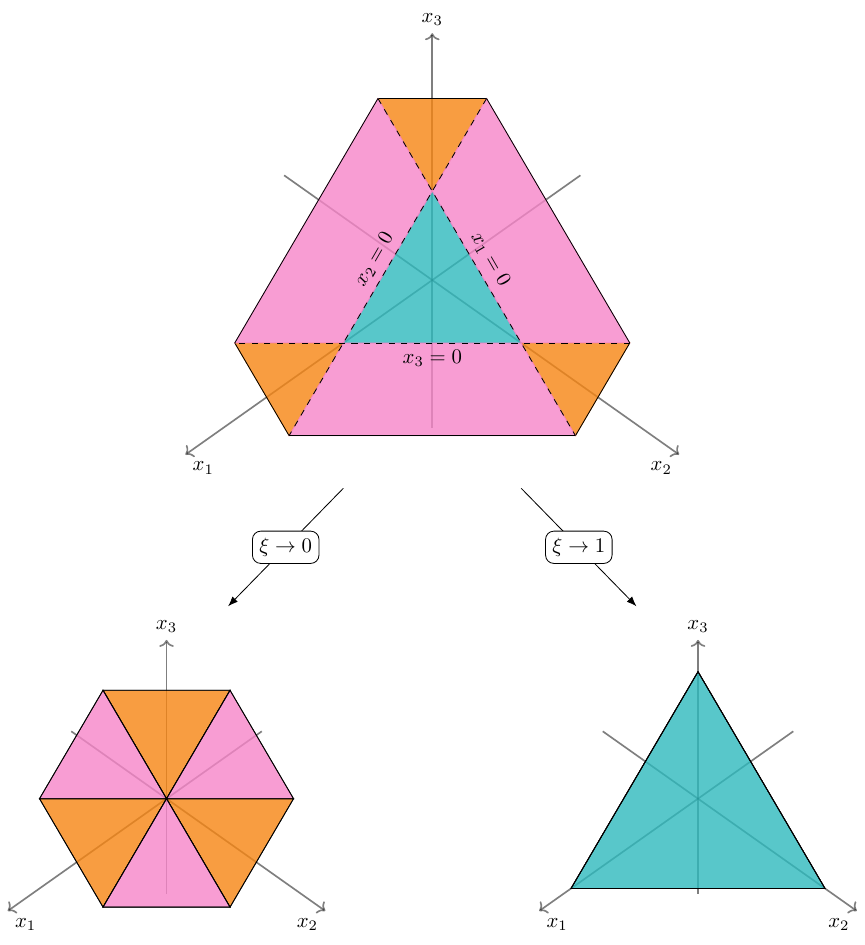}
\caption{Geometric representation of the TDA support for a generic skewness $ 0 < \xi < 1 $ (top), and for the limiting cases $\xi = 0$ and $\xi = 1$ (bottom left and bottom right, respectively). For $ 0 < \xi < 1 $, each internal line corresponds to a momentum fraction $ x_{ j } = 0 $ ($ j = 1, 2, 3 $), with the momentum fraction decreasing in the perpendicular direction and toward the center of the support. The central (aquamarine) triangle corresponds to the ERBL region, the three outer (orange) triangles  to the DGLAP type-I regions, and the three outer (pink) trapezoids to the DGLAP type-II regions. For $ \xi = 0 $, the central ERBL region collapses into a point and the support becomes a regular hexagon, divided into six equilateral triangles that alternate between the DGLAP type-I (orange) and the DGLAP-type II (pink) regions. For $ \xi = 1 $, the triangular ERBL region expands to cover the entirety of the support. (Color online.)}
\label{fig:tda_support_limits_and_erbl_bound}
\end{figure}

In order to implement the scale evolution of TDAs, we need to understand their support with respect to the longitudinal momentum fractions $ x_{ j } $ ($ j = 1, 2, 3 $). These variables have values in the intervals (\ref{eq:x_limits}) and are constrained by Eq. (\ref{eq:momentum_fracs_constrain}), resulting in an irregular hexagon orthogonal to the direction $ \left( 1, 1, 1 \right) $ in $ x_{ 1 } x_{ 2 } x_{ 3 } $-space. The shape of the support depends on the skewness $ \xi $ as represented in Fig.~\ref{fig:tda_support_limits_and_erbl_bound}: the upper part of the figure shows the support for a generic value $ 0 < \xi < 1 $ as viewed from the direction orthogonal to the hexagon, i.e., along $ \left( 1 , 1 , 1 \right) $, while the lower part of the figure shows how the support morphs in the limits $ \xi \rightarrow 0 $ and $ \xi \rightarrow 1 $. In general, the lines $ x_{ j } = 0 $ divide the support into seven regions with different physical interpretation:
\begin{itemize}
\item The ERBL region, where all longitudinal momentum fractions are positive, interpreted as the emission of three quarks in the nucleon-to-pion transition. Specifically, all momentum fractions have values in $ \left[ 0, 2 \xi \right] $. Geometrically, the ERBL region is the central equilateral triangle in the upper part of Fig.~\ref{fig:tda_support_limits_and_erbl_bound}.
\item The DGLAP type-I regions, where one longitudinal momentum fraction is positive and two are negative, interpreted as the emission of one quark and the absorption of two antiquarks in the nucleon-to-pion transition. The positive momentum fraction is in the interval $ \left[ 2 \xi , 1 + \xi \right] $, while the negative ones take values in $ \left[ - 1 + \xi , 0 \right] $. Geometrically, the DGLAP-I regions are the three outer equilateral triangles in the upper part of Fig.~\ref{fig:tda_support_limits_and_erbl_bound}.
\item The DGLAP type-II regions, where two longitudinal momentum fractions are positive and one is negative, interpreted as the emission of two quarks and the absorption of one antiquark in the nucleon-to-pion transition. The positive momentum fractions are in the interval $ \left[ 2 \xi , 1 + \xi \right] $, while the negative one takes values in $ \left[ - 1 + \xi , 0 \right] $. Geometrically, the DGLAP-II regions are the three outer isosceles trapezoids in the upper part of Fig.~\ref{fig:tda_support_limits_and_erbl_bound}.
\end{itemize}
In the limit $ \xi = 0 $, the support becomes a regular hexagon (bottom left in Fig.~\ref{fig:tda_support_limits_and_erbl_bound}), divided into six equilateral triangles that alternate between DGLAP-I and DGLAP-II regions, the ERBL region having collapsed into the central point of the hexagon. In this limit, as we can see from Eq. (\ref{eq:skewness}), there is no exchange of longitudinal momentum, i.e., $ \Delta^{ + } = 0 $. On the other hand, in the limit $ \xi = 1 $ the ERBL region expands to cover the entirety of the support (bottom right in Fig.~\ref{fig:tda_support_limits_and_erbl_bound}). In this limit, the final-state pion carries zero longitudinal momentum, i.e., $ p_{ \pi }^{ + } = 0 $.

\begin{figure}[ht]
\centering
\includegraphics{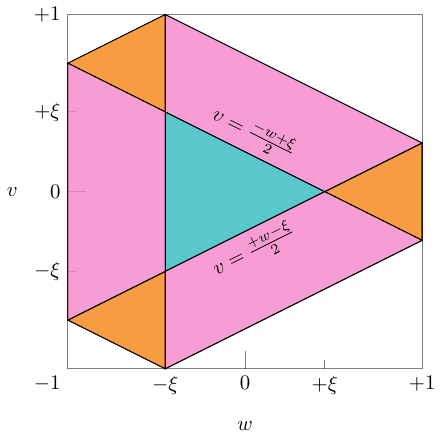}
\caption{Representation of the support of a TDA in the $ wv $-plane (\ref{eq:wv_coordinates}) for a generic value of the skewness $ 0 < \xi < 1 $. The boundaries between regions are the lines $ w = - \xi , \, v = \pm \left( \xi - w \right) / 2 $. The color coding of the regions is the same as in Fig.~\ref{fig:tda_support_limits_and_erbl_bound} (Color online.)}
\label{fig:support_wv_variables}
\end{figure}

Following Ref.~\cite{Pire:2021hbl}, rather than working with the three dependent momentum fractions, we introduce a set of two independent quark--diquark coordinates, defined as
\begin{equation}
w_{ j } = x_{ j  } - \xi , \qquad v_{ j } = \frac{ 1} { 2 } \sum_{ k, l = 1 }^{ 3 } \varepsilon_{ j k l } x_{ k },
\label{eq:quarkdiquark_coordinates}
\end{equation}
for a choice of $ j = 1, 2, 3$. For definiteness, we fix $ j = 3 $, which means that we are considering the two up quarks in the definition (\ref{eq:uud_operator_LCgauge}) as the diquark system. Dropping the indices from now on for brevity, we have
\begin{equation}
w \coloneq{} w_{ 3 } = x_{ 3 } - \xi , \qquad v \coloneq{} v_{ 3 } = \frac{ x_{ 1 } - x_{ 2 } }{ 2 } ,
\label{eq:wv_coordinates}
\end{equation}
with ranges
\begin{equation}
w \in \left[ - 1, 1 \right] \! , \qquad v \in \left[ - 1 + \frac{ \lvert w + \xi \rvert }{ 2 } , 1 - \frac{ \lvert w + \xi \rvert }{ 2 } \right] \! .
\label{wv_limits}
\end{equation}
The support in terms of the coordinates $ w, v $ is represented for a generic value of the skewness $ 0 < \xi < 1 $ in Fig.~\ref{fig:support_wv_variables}, where the boundaries between regions are now the lines $ w = - \xi , \, v = \pm \left( \xi - w \right) / 2 $.

\section{Scale Evolution of TDAs}
\label{sec:tda_scale_evo}

\subsection{One-loop evolution equations for TDAs}
\label{subsec:tda_oneloop_evo_eqs}

The scale evolution of twist-three distributions is determined by two-particle kernels, of which two nontrivial ones, denoted by $ \widehat{ \mathcal{ H } } , \mathcal{ H }^{ + } $, apply to TDAs~\cite{Braun:2009mi}. Consider a generic distribution $ \varphi = \varphi \! \left( x_{ a }, x_{ b } \right) $, where $ x_{ a }, x_{ b } $ are the two longitudinal momentum fractions~(\ref{eq:x_limits}) that we consider as independent after imposing the constraint~(\ref{eq:momentum_fracs_constrain}). At one-loop order, the actions of $ \widehat{ \mathcal{ H } } , \mathcal{ H }^{ + } $ on $ \varphi $ are given by
\begin{alignat}{1}
  \left( \widehat{ \mathcal{ H } }_{ a b } \otimes \varphi \right) \! \left( x_{ a }, x_{ b } \right) =
& - \int \! \left[ d x_{ a }' d x_{ b }' \right]  \delta \! \left( x_{ a }' + x_{ b }' - \left( x_{ a } + x_{ b } \right) \right) \Theta \! \left( x_{ a }, x_{ a }' - x_{ a } \right) \frac{ x_{ a } }{ x_{ a }' \left( x_{ a }' - x_{ a } \right) } \left( \varphi \! \left( x_{ a }', x_{ b }' \right) - \varphi \! \left( x_{ a }, x_{ b } \right) \right) \nonumber \\
& + \theta \! \left( x_{ a } + x_{ b } - 2 \xi \right) \int_{ \left[ - \infty , - 1 - \xi + x_{ a } + x_{ b } \right] \bigcup{} \left[ 1 + \xi , + \infty \right] } \! d x_{ a }' \Theta \! \left( x_{ a }, x_{ a }' - x_{ a } \right) \frac{ x_{ a } }{ x_{ a }' \left( x_{ a }' - x_{ a } \right) } \varphi \! \left( x_{ a }, x_{ b } \right) \nonumber \\
& + \theta \! \left( 2 \xi - x_{ a } - x_{ b } \right) \int_{ \left[ - \infty , - 1 + \xi \right] \bigcup{} \left[ 1 - \xi + x_{ a } + x_{ b } , + \infty \right] } \! d x_{ a }' \Theta \! \left( x_{ a }, x_{ a }' - x_{ a } \right) \frac{ x_{ a } }{ x_{ a }' \left( x_{ a }' - x_{ a } \right) } \varphi \! \left( x_{ a }, x_{ b } \right) \nonumber \\
& - \int \! \left[ d x_{ a }' d x_{ b }' \right] \delta \! \left( x_{ a }' + x_{ b }' - \left( x_{ a } + x_{ b } \right) \right) \Theta \! \left( x_{ b }, x_{ b }' - x_{ b } \right) \frac{ x_{ b } }{ x_{ b }' \left( x_{ b }' - x_{ b } \right) } \left( \varphi \! \left( x_{ a }', x_{ b }' \right) - \varphi \! \left( x_{ a }, x_{ b } \right) \right) \nonumber \\
& + \theta \! \left( x_{ a } + x_{ b } - 2 \xi \right) \int_{ \left[ - \infty , - 1 - \xi + x_{ a } + x_{ b } \right] \bigcup{} \left[ 1 + \xi , + \infty \right] } \! d x_{ b }' \Theta \! \left( x_{ b }, x_{ b }' - x_{ b } \right) \frac{ x_{ b } }{ x_{ b }' \left( x_{ b }' - x_{ b } \right) } \varphi \! \left( x_{ a }, x_{ b } \right) \nonumber \\
& + \theta \! \left( 2 \xi - x_{ a } - x_{ b } \right) \int_{ \left[ - \infty , - 1 + \xi \right] \bigcup{} \left[ 1 - \xi + x_{ a } + x_{ b } , + \infty \right] } \! d x_{ b }' \Theta \! \left( x_{ b }, x_{ b }' - x_{ b } \right) \frac{ x_{ b } }{ x_{ b }' \left( x_{ b }' - x_{ b } \right) } \varphi \! \left( x_{ a }, x_{ b } \right) \! ,
\label{eq:hat_kernel_convo_general}
\end{alignat}
and
\begin{alignat}{1}
  \left( \mathcal{ H }_{ a b }^{ + } \otimes \varphi \right) \! \left( x_{ a }, x_{ b } \right)
& = \int \! \left[ d x_{ a }' d x_{ b }' \right] \delta \! \left( x_{ a }' + x_{ b }' - \left( x_{ a } + x_{ b } \right) \right) \Theta \! \left( - x_{ a }, x_{ b }, x_{ a } - x_{ a }' \right) \frac{ x_{ a }' - x_{ a } }{ x_{ a }' x_{ b }' } \varphi \! \left( x_{ a }', x_{ b }' \right) \nonumber \\
& + \int \! \left[ d x_{ a }' d x_{ b }' \right] \delta \! \left( x_{ a }' + x_{ b }' - \left( x_{ a } + x_{ b } \right) \right) \Theta \! \left( x_{ a }, x_{ b }, x_{ a }' - x_{ a } \right) \frac{ x_{ a } }{ x_{ a }' \left( x_{ a } + x_{ b } \right) } \varphi \! \left( x_{ a }', x_{ b }' \right) \nonumber \\
& + \int \! \left[ d x_{ a }' d x_{ b }' \right] \delta \! \left( x_{ a }' + x_{ b }' - \left( x_{ a } + x_{ b } \right) \right) \Theta \! \left( x_{ a }, x_{ b }, x_{ b }' - x_{ b } \right) \frac{ x_{ b } }{ x_{ b }' \left( x_{ a } + x_{ b } \right) } \varphi \! \left( x_{ a }', x_{ b }' \right) \! .
\label{eq:plus_kernel_convo_general}
\end{alignat}
In the constrained integration
\begin{equation}
\int \! \left[ d x_{ a }' d x_{ b }' \right] \delta \! \left( x_{ a }' + x_{ b }' - \left( x_{ a } + x_{ b } \right) \right) \! ,
\label{eq:mod_constrained_integration_general}
\end{equation}
we defined
\begin{equation}
\int \! \left[ d x_{ a } d x_{ b } \right] = \int_{ \left[ - 1 + \xi , 1 + \xi \right]^{ 2 } } \! d x_{ a } d x_{ b } \theta \! \left( x_{ a } + x_{ b } + 1 - \xi \right) \theta \! \left( 1 + \xi - x_{ a } - x_{ b } \right) \! .
\label{eq:constrained_integration_general}
\end{equation}
The integrals are further constrained by
\begin{equation}
\Theta \! \left( y_{ 1 }, y_{ 2 }, ..., y_{ N } \right) = \prod_{ n = 1 }^{ N } \theta \! \left( y_{ n } \right) -  \prod_{ n = 1 }^{ N } \theta \! \left( - y_{ n } \right) \! ,
\label{eq:big_theta_def}
\end{equation}
where $ \theta $ is the Heaviside step function.

\begin{figure}[ht]
\centering
\begin{minipage}{\textwidth / 3}
\includegraphics{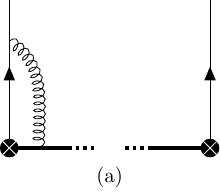}
\end{minipage}%
\begin{minipage}{\textwidth / 3}
\includegraphics{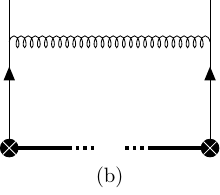}
\end{minipage}%
\begin{minipage}{\textwidth / 3}
\includegraphics{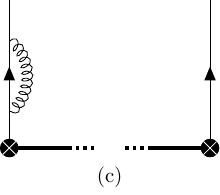}
\end{minipage}
\caption{One-loop diagrams contributing to the scale evolution of twist-three TDAs. The quark operators are evaluated at the crossed-circle nodes and are connected by thick lightlike Wilson lines. Diagram~(a) represents a gluon exchange between a quark and its Wilson line, diagram~(b) a gluon exchange between two quarks of opposite helicity, and diagram~(c) a quark self-energy. Permutations of all possible gluon attachments are implied.}
\label{fig:tda_one_loop_evo_diags}
\end{figure}

The helicity amplitudes~(\ref{eq:helicity_amplitudes_def}) evolve autonomously at one-loop order as
\begin{equation}
\frac{ \partial }{ \partial \ln \mu } T^{ \Lambda }_{ \lambda_{ 1 } \lambda_{ 2 } \lambda_{ 3 } } \! \left( x; \mu \right) = - \frac{ \alpha_{ s } \! \left( \mu \right) }{ 2 \pi } \left[ \left( 1 + \frac{ 1 }{ N_{ c } } \right) \left( \mathcal{ H } \otimes T^{ \Lambda }_{ \lambda_{ 1 } \lambda_{ 2 } \lambda_{ 3 } } \right) + \frac{ 3 }{ 2 } C_{ F } T^{ \Lambda }_{ \lambda_{ 1 } \lambda_{ 2 } \lambda_{ 3 } } \right] \! \left( x; \mu \right) \! ,
\label{eq:tda_evo}
\end{equation}
where $ T^{ \Lambda }_{ \lambda_{ 1 } \lambda_{ 2 } \lambda_{ 3 } } \! \left( x; \mu \right) = T^{ \Lambda }_{ \lambda_{ 1 } \lambda_{ 2 } \lambda_{ 3 } } \! \left( x_{ 1 }, x_{ 2 } , x_{ 3 } , \xi , \Delta^{ 2 } ; \mu \right) $, the scale-dependent strong coupling is
\begin{equation}
\alpha_{ s } \! \left( \mu \right) = \frac{ g^{ 2 } \! \left( \mu \right) }{ 4 \pi } ,
\label{eq:alpha_strong_def}
\end{equation}
$ N_{ c } $ is the number of colors, and $ C_{ F } = \left( N_{ c }^{ 2 } - 1 \right) / \left( 2 N_{ c } \right) $. The evolution kernel $ \mathcal{ H } $ is a linear combination of $ \widehat{ \mathcal{ H } } , \mathcal{ H }^{ + } $, depending on the helicities of the partons:
\begin{itemize}
\item When all helicities are aligned ($ \lambda_{ 1 } = \lambda_{ 2 } = \lambda_{ 3 } $), i.e., for a spin-$ \left( 3 / 2 \right) $ baryon, we have
\begin{equation}
\mathcal{ H }_{ \lambda_{ 1 } = \lambda_{ 2 } = \lambda_{ 3 } } = \widehat{ \mathcal{ H } }_{ 1 2 } + \widehat{ \mathcal{ H } }_{ 1 3 } + \widehat{ \mathcal{ H } }_{ 2 3 } .
\label{eq:decuplet_evo_kernel}
\end{equation}
\item When one helicity is opposite to the others ($ \lambda_{ j } \neq \lambda_{ k } = \lambda_{ l } $), i.e., for a spin-$ \left( 1 / 2 \right) $ baryon such as the nucleon, we have
\begin{equation}
\mathcal{ H }_{ \lambda_{ j } \neq \lambda_{ k } = \lambda_{ l } } = \widehat{ \mathcal{ H } }_{ 1 2 } + \widehat{ \mathcal{ H } }_{ 1 3 } + \widehat{ \mathcal{ H } }_{ 2 3 } - \mathcal{ H }^{ + }_{ j k } - \mathcal{ H }^{ + }_{ j l } .
\label{eq:octet_evo_kernel}
\end{equation}
\end{itemize}
The one-loop diagrams contributing to the evolution of twist-three TDAs are represented in Fig.~\ref{fig:tda_one_loop_evo_diags}. The quark operators are evaluated at the crossed-circle nodes and are connected by thick lightlike Wilson lines.  Gluon exchange between a quark and its Wilson line is encoded in $ \widehat{ \mathcal{ H } } $, while gluon exchange between two quarks, which occurs only  with fermions of opposite helicity, is encoded in $ \mathcal{ H }^{ + } $. The term proportional to the identity operator corresponds to the quark self-energy. Permutations of all possible gluon attachments are implied.

\subsection{Strategy for the numerical evolution of TDAs}
\label{subsec:tda_num_evo_strat}

The evolution equation~(\ref{eq:tda_evo})  must be solved numerically. A straightforward approach would be to discretize the domain by introducing a grid over the TDA support. However, the computational cost grows rapidly with the grid density because the integral kernels in Eqs.~(\ref{eq:hat_kernel_convo_general}) and (\ref{eq:plus_kernel_convo_general}) depend on two pairs of independent variables. Moreover, the support of TDAs has a nontrivial structure divided into regions underlying different physical mechanisms, as summarized in Fig.~\ref{fig:support_wv_variables}. Therefore, it is difficult to devise a grid that allows both fast and accurate computations. We propose to bypass the construction of the grid by expanding the TDAs in a basis of orthonormal polynomials, reformulating the numerical implementation of Eq.~(\ref{eq:tda_evo}) into a simpler problem. As a first step, we rescale the variable $ v $ of the quark--diquark coordinates in Eq.~(\ref{eq:wv_coordinates})  so that it spans the standard interval $ \left[ - 1, + 1 \right] $, i.e.,
\begin{equation}
\left( w, v \right) \mapsto \left( w, t = \frac{ v }{ 1 - \dfrac{\lvert w + \xi \rvert }{ 2 } } = \frac{ v }{ J \! \left( w \right) } \right) \! , \quad w, t \in \left[ - 1, + 1 \right] \! ,
\label{eq:wr_coordinates_and_limits}
\end{equation}
where $ J \! \left( w \right) $ is the Jacobian of the inverse transformation. We introduce two sets of orthonormal polynomials $ \left\{ p_{ j } \! \left( w \right) \right\}_{ j = 0 }^{ + \infty }, \left\{ q_{ k } \! \left( t \right) \right\}_{ k = 0 }^{ + \infty } $ with weight functions $ \omega , \tau $, respectively, i.e.,
\begin{equation}
\int_{ - 1 }^{ + 1 } \! d w \, \omega \! \left( w \right) p_{ j } \! \left( w \right) p_{ m } \! \left( w \right) = \delta_{ j m } , \qquad \int_{ - 1 }^{ + 1 } \! d t \, \tau \!\left( t \right) q_{ k } \! \left( t \right) q_{ n } \! \left( t \right) = \delta_{ k n } .
\label{eq:wr_poly_orthonormality}
\end{equation}
Defining
\begin{equation}
F_{ j } \! \left( w \right) = \sqrt{ \frac{ \omega \! \left( w \right) }{ J \! \left( w \right) } } p_{ j } \! \left( w \right) \! , \qquad G_{ k } \! \left( t \right) = \sqrt{ \tau \! \left( t \right) } q_{ k } \! \left( t \right) \! ,
\label{eq:wr_basis_def}
\end{equation}
we have the orthonormality relations
\begin{equation}
\int_{ - 1 }^{ + 1 } \! d w \, J \! \left( w \right) F_{ j } \! \left( w \right) F_{ m } \! \left( w \right) = \delta_{ j m } , \qquad \int_{ - 1 }^{ + 1 } \! d t \, G_{ k } \! \left( t \right) G_{ n } \! \left( t \right) = \delta_{ k n } .
\label{eq:wr_basis_orthonormality}
\end{equation}
Then we can expand the dependence of a TDA on $ w $ and $ t $ as
\begin{equation}
T^{ \Lambda }_{ \lambda_{ 1 } \lambda_{ 2 } \lambda_{ 3 } } \! \left( x \! \left( w, t \right) \! ; \mu \right) = \sum_{ j, k = 0 }^{ +\infty } c_{ j k } \! \left( \mu \right) F_{ j } \! \left( w \right) G_{ k } \! \left( t \right) \! ,
 \label{eq:tda_wt_expansion}
\end{equation}
where
\begin{equation}
x_{ 1 } \! \left( w, t \right) = J \! \left( w \right) t + \frac{ \xi - w }{ 2 },  \quad x_{ 2 } \! \left( w, t \right) = - J \! \left( w \right) t + \frac{ \xi - w }{ 2 },  \quad x_{ 3 } \! \left( w, t \right) = w + \xi .
\label{eq:x_from_wt}
\end{equation}
From the orthonormality conditions~(\ref{eq:wr_basis_orthonormality}), the coefficients of the expansion are given by
\begin{equation}
c_{ j k } \! \left( \mu \right) = \int_{ - 1 }^{ + 1 } \! d w \, J \! \left( w \right) \int_{ - 1 }^{ + 1 } \! d t \, F_{ j } \! \left( w \right) G_{ k } \! \left( t \right) T^{ \Lambda }_{ \lambda_{ 1 } \lambda_{ 2 } \lambda_{ 3 } } \! \left( x \! \left( w, t \right) \! ; \mu \right) \! .
\label{eq:tda_on_basis_coeffs}
\end{equation}
Note that the integration over $ w $ and $ t $ in Eq.~(\ref{eq:tda_on_basis_coeffs}) is equivalent to the integration over $ x_{ a } $ and $ x_{ b } $ in Eq.~(\ref{eq:constrained_integration_general}), i.e.,
\begin{equation}
 \int_{ - 1 }^{ + 1 } \! d w \, J \! \left( w \right) \int_{ - 1 }^{ + 1 } \! d t = \int_{ \left[ - 1 + \xi , 1 + \xi \right]^{ 2 } } \! d x_{ a } d x_{ b } \theta \! \left( x_{ a } + x_{ b } + 1 - \xi \right) \theta \! \left( 1 + \xi - \left( x_{ a } + x_{ b } \right) \right) \! ,
\label{eq:constrained_integration_general_vs_wt_integration}
\end{equation}
where $ a, b = 1 , 2, 3 $, $ a < b $.

The orthonormal basis functions $ F_{ j }, G_{ k } $ in the TDA expansion~(\ref{eq:tda_wt_expansion}) carry the dependence on the support variables, while the scale dependence is encoded purely in the coefficients of the expansion. Projecting both sides of Eq.~(\ref{eq:tda_evo}) onto the orthonormal basis yields the  system of evolution equations for the coefficients $ c_{ j k } \! \left( \mu \right) $. For the left-hand side, by exchanging the order of integral and derivative, we find
\begin{equation}
\int_{ - 1 }^{ + 1 } \! d w \, J \! \left( w \right) \int_{ - 1 }^{ + 1 } \! d t \, F_{ j } \! \left( w \right) G_{ k } \! \left( t \right) \frac{ \partial }{ \partial \ln \mu } T^{ \Lambda }_{ \lambda_{ 1 } \lambda_{ 2 } \lambda_{ 3 } } \! \left( x \! \left( w, t \right) \! ; \mu \right) = \frac{ d }{ d \ln \mu } c_{ j k } \! \left( \mu \right) \! .
\label{eq:tda_evo_leftside_projected}
\end{equation}
Analogously, for the second term on the right-hand side we have
\begin{equation}
\int_{ - 1 }^{ + 1 } \! d w \, J \! \left( w \right) \int_{ - 1 }^{ + 1 } \! d t \, F_{ j } \! \left( w \right) G_{ k } \! \left( t \right) \frac{ 3 }{ 2 } C_{ F } T^{ \Lambda }_{ \lambda_{ 1 } \lambda_{ 2 } \lambda_{ 3 } } \! \left( x \! \left( w, t \right) \! ; \mu \right) = \frac{ 3 }{ 2 } C_{ F } c_{ j k } \! \left( \mu \right) \! .
\label{eq:tda_evo_rightside2_projected}
\end{equation}
For the first term on the right-hand side, substituting the expansion~(\ref{eq:tda_wt_expansion}), we find
\begin{equation}
\int_{ - 1 }^{ + 1 } \! d w \, J \! \left( w \right) \int_{ - 1 }^{ + 1 } \! d t \, F_{ j } \! \left( w \right) G_{ k } \! \left( t \right) \left( 1 + \frac{ 1 }{ N_{ c } } \right) \left( \mathcal{ H } \otimes T^{ \Lambda }_{ \lambda_{ 1 } \lambda_{ 2 } \lambda_{ 3 } } \right) \! \left( x \! \left( w, t \right) \! ; \mu \right) = \left( 1 + \frac{ 1 }{ N_{ c } } \right) \sum_{ m, n = 0 }^{ + \infty } \mathcal{ H }_{ j k m n } c_{ m n } \! \left( \mu \right) \! ,
\label{eq:tda_evo_rightside1_projected}
\end{equation}
where we have defined the kernel matrix
\begin{equation}
\mathcal{ H }_{ j k m n } = \int_{ - 1 }^{ + 1 } \! d w \, J \! \left( w \right) \int_{ - 1 }^{ + 1 } \! d t \, F_{ j } \! \left( w \right) G_{ k } \! \left( t \right) \left( \mathcal{ H } \otimes F_{ m } G_{ n } \right) \! \left( x \! \left( w, t \right) \right) \! .
\label{eq:kernel_matrix_rep}
\end{equation}
Combining these contributions results in a system of ordinary differential equations, i.e.,
\begin{equation}
\frac{ d }{ d \ln \mu } c_{ j k } \! \left( \mu \right) = - \frac{ \alpha_{ s } \! \left( \mu \right) }{ 2 \pi } \left[ \left( 1 + \frac{ 1 }{ N_{ c } } \right) \sum_{ m, n = 0 }^{ + \infty } \mathcal{ H }_{ j k m n } c_{ m n } \! \left( \mu \right) + \frac{ 3 }{ 2 } C_{ F } c_{ j k } \! \left( \mu \right) \right] \! ,
\label{eq:tda_on_basis_coeffs_evo}
\end{equation}
which is equivalent to Eq.~(\ref{eq:tda_evo}). The evolution for the coefficients is given by a simple system of linear differential equations, having shifted the original numerical complexity into precomputing the matrix elements $ \mathcal{ H }_{ j k m n } $ of Eq.~(\ref{eq:kernel_matrix_rep}). The number of integrals to calculate depends on how many terms in the expansion~(\ref{eq:tda_wt_expansion}) are needed for a good approximation of the TDA. The explicit expressions of these integrals are presented in Appendix~\ref{sec:tda_evo_kernel_matrix_integrals} in a form ready for direct numerical implementation. Finding an effective basis is straightforward because we can leverage our knowledge of the model, as we will show in the Sec.~\ref{subsec:tda_evo_eg}.

\subsection{Limiting cases for the evolution}
\label{subsec:limiting_cases}

Before moving to the numerical results, we would like to comment on the domain of applicability of the approach.
For $ \xi $ in the bulk of its support, the method presented before can be applied with reasonable success because all regions are well defined and with comparable areas.

In the limit of small skewness, the ERBL region becomes small, and the evolution drives a steep rise near the origin, which becomes a singularity for $ \xi = 0 $. Since the origin does not represent a special point in the construction, but is simply in the interior of the support of the basis functions, the polynomial expansion cannot faithfully capture the features induced by evolution, and therefore cannot be applied reliably. At very small skewness, it is plausible that using the $ \xi = 0 $ constructions and evolution is a fair approximation, which should however be tested with methods that are currently not available, both because the twist-three PDF evolution of Ref.~\cite{Rodini:2024usc} does not support the case of three-quark correlators and because one would need a direct implementation of the TDA evolution in this regime.

In the opposite limit $ \xi \rightarrow 1 $, the evolution equations reduce to the ERBL equations, whose eigenfunctions are known analytically, see Ref.~\cite{Pire:2021hbl}. The construction in this case is similar to that of Sec.~\ref{subsec:tda_num_evo_strat}, with the added benefit that we can use  directly the eigenfunctions of the evolution kernel as the expansion basis, reducing the leading-order evolution to a diagonal system that is straightforward to implement numerically.

The discussion of the qualitative features of evolution in the following section is therefore understood to hold in the range of moderate values of $ \xi $.

\subsection{Example of implemented evolution}
\label{subsec:tda_evo_eg}

\begin{figure}[ht]
\centering
\includegraphics[width=0.49\textwidth]{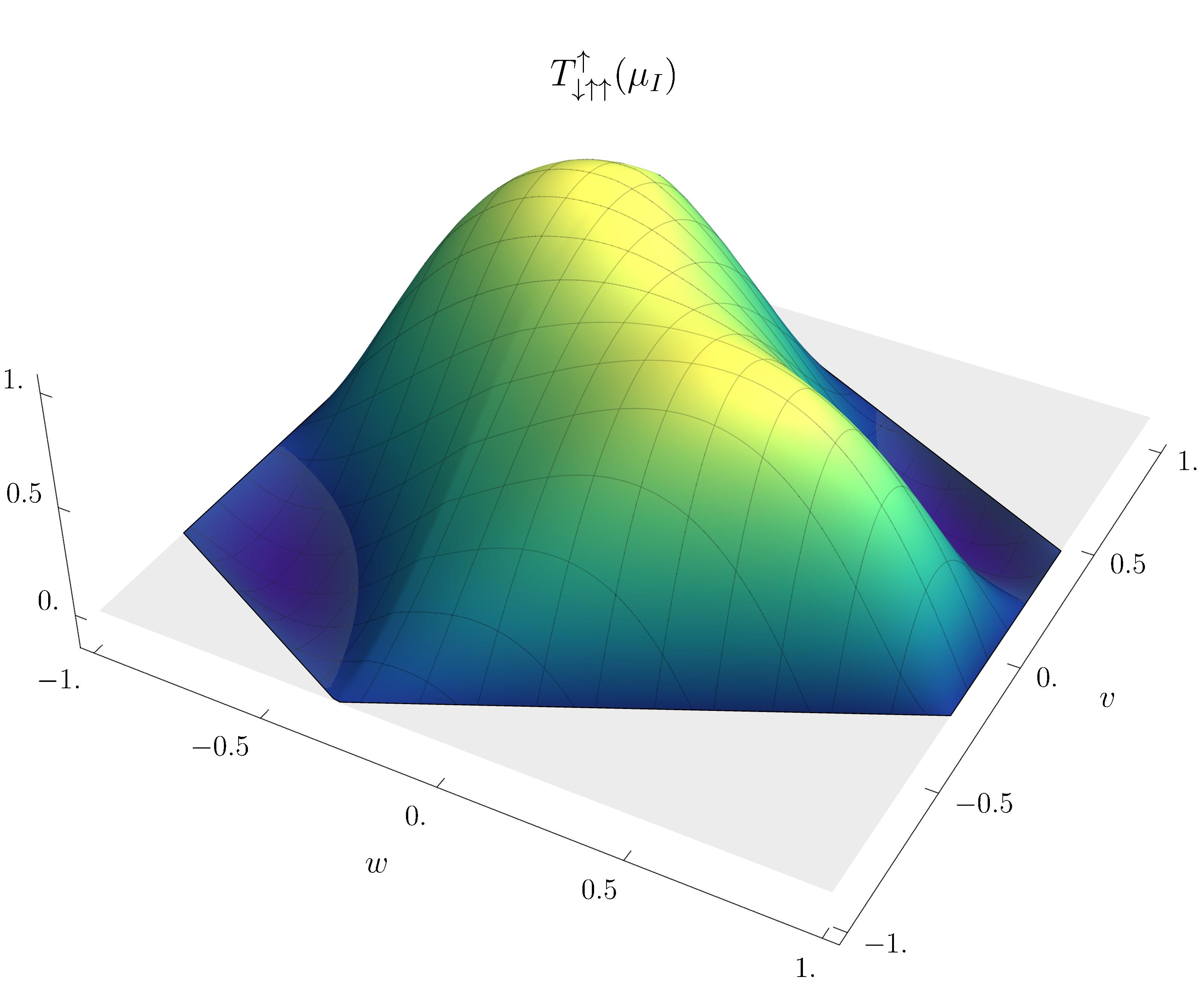}
\hfill
\includegraphics[width=0.49\textwidth]{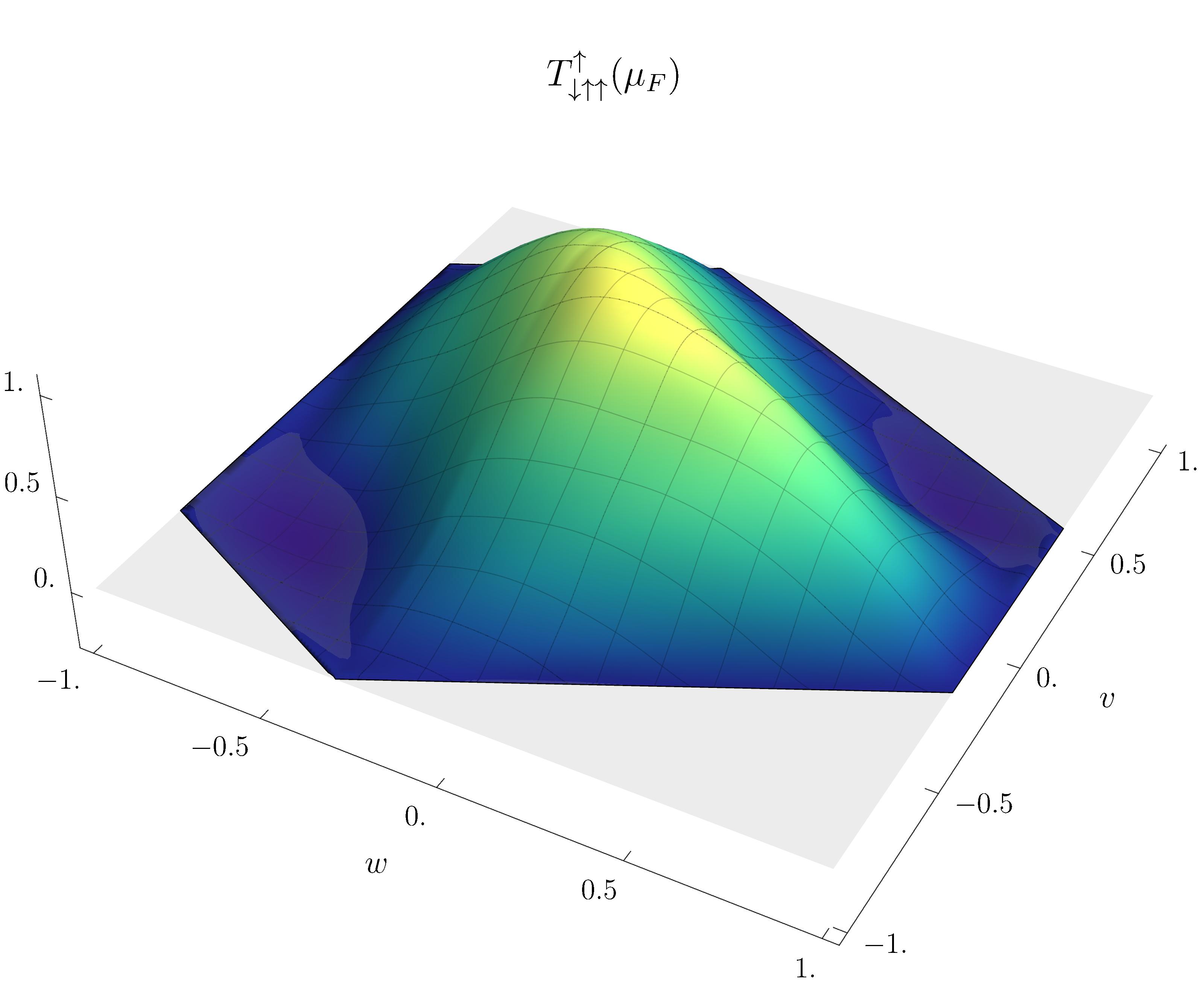}
\caption{Model for the helicity amplitude $ T^{ \uparrow }_{ \downarrow \uparrow \uparrow } \! \left( \mu \right) $ as a function of $ w, v $ at the initial scale $ \mu_{ I } = 1 \, \text{GeV} $ (left) and after evolution up to the final scale $ \mu_{ F } = \sqrt{10} \, \text{GeV} $ (right).}
\label{fig:T_UP_downupup_toy}
\end{figure}

The first step in our numerical strategy is to determine the coefficients of the expansion in an orthonormal basis~(\ref{eq:wr_basis_def}) for the input model of TDA at the initial scale $ \mu_{ I } $. Since our primary goal is to investigate the general features of the evolution rather than the details of a specific model, we will use a simple parametrization for the helicity amplitudes, i.e.,
\begin{equation}
T^{ \Lambda }_{ \lambda_{ 1 } \lambda_{ 2 } \lambda_{ 3 } } \! \left( w, t; \mu_{ I } \right) = \left( 1 - w^{ 2 } \right)^{ \rho } \left( 1 - t^{ 2 } \right)^{ \sigma } \left( 1 - \eta w t \right) \! ,
\label{eq:tda_toy_model}
\end{equation}
where $ \rho, \sigma > 0 $ and $ \eta \in \mathbb{ R } $. The first two factors in the parametrization~\eqref{eq:tda_toy_model} ensure the vanishing behavior at the boundary of the support, while the last factor reproduces the kind of structure found in actual model of TDA at an initial scale of around $ 1 \, \text{GeV} $. As an example, we will consider $ \rho = 1 = \sigma $, $ \eta = 3  $ for a proton with positive helicity and the amplitude for $ \lambda_{ 1 } < 0 $, $ \lambda_{ 2 }, \lambda_{ 3 } > 0 $. The resulting parametrization
\begin{equation}
T^{ \uparrow }_{ \downarrow \uparrow \uparrow } \! \left( w, t; \mu_{ I } = 1 \, \text{Gev} \right) = \left( 1 - w^{ 2 } \right) \left( 1 - t^{ 2 } \right) \left( 1 - 3 w t \right)
\label{eq:T_UP_downupup_toy}
\end{equation}
is shown in the left plot of Fig.~\ref{fig:T_UP_downupup_toy} as a function of the $ \left( w , v \right) $-variables in Eq.~(\ref{eq:wv_coordinates}) at skewness $ \xi = 0.3 $.
 Note that, by choosing $ \eta \neq 0 $, the plot is not symmetric under $ v \leftrightarrow - v $, i.e., under $ x_{ 1 } \leftrightarrow x_{ 2 } $ (see Eq.~(\ref{eq:wv_coordinates})); this is expected since, by the definition in Eq.~(\ref{eq:uud_operator_LCgauge}), the first two quarks have the same flavor, but opposite helicities. The corresponding evolution kernel is
\begin{equation}
\mathcal{ H }_{ \lambda_{ 1 } \neq \lambda_{ 2 } = \lambda_{ 3 } } = \widehat{ \mathcal{ H } }_{ 1 2 } + \widehat{ \mathcal{ H } }_{ 1 3 } + \widehat{ \mathcal{ H } }_{ 2 3 } - \mathcal{ H }^{ + }_{ 1 2 } - \mathcal{ H }^{ + }_{ 1 3 } .
\label{eq:T_UP_downupup_evo_kernel}
\end{equation}

To construct an optimal expansion basis, we recall that the Gegenbauer polynomials $ C_{ l }^{ (\alpha) } \! \left( z  \right) $ of degree $l$ are orthogonal on the interval $ \left[ - 1, + 1 \right] $ with respect to the weight function $ \zeta \! \left( z \right) = \left( 1 - z^{ 2 } \right)^{ \alpha - \left( 1 / 2 \right) } $.
One of the criteria for selecting  a good basis of polynomials is that it matches as closely as possible the asymptotic behavior at large momentum fractions of the actual model under consideration. This minimizes the difficulties related to the reconstruction of the model from a limited set of coefficients, especially when the model has nontrivial features in the bulk of the support. Matching the boundary behavior of Eq.~(\ref{eq:T_UP_downupup_toy}) requires $ \alpha - ( 1 / 2 ) = 1 $. Explicitly, we take
\begin{equation}
F_{ j } \! \left( w \right) = \mathcal{ N }_{ j }^{(3/2)} \sqrt{ \frac{ 1 - w^{ 2 } }{ J \! \left( w \right) } } C_{ j }^{(3/2)} \! \left( w \right) \! , \qquad G_{ k } \! \left( t \right) = \mathcal{ N }_{ k }^{(3/2)} \sqrt{ 1 - t^{ 2 } } C_{ k }^{(3/2)} \! \left( t \right) \! ,
\label{eq:wr_on_basis_eg}
\end{equation}
where $\mathcal{ N }_{ l }^{ (\alpha) } $ is the normalization of $ C_{ l }^{ (\alpha) } $, i.e.,
\begin{equation}
\mathcal{ N }_{ l }^{ (\alpha) } =\frac{ 2^{ \alpha } \sqrt{ l! \left( l + \alpha \right) } \Gamma \! \left( \alpha \right) }{ \sqrt{ 2 \pi \Gamma \! \left( l + 2 \alpha \right) } } .
\label{eq:gegen_normalization}
\end{equation}
With this choice of basis, we can reproduce the expression in Eq.~(\ref{eq:T_UP_downupup_toy}) with an accuracy better than $ 1 \% $ by truncating the expansion in Eq.~(\ref{eq:tda_wt_expansion}) at polynomials of degree ten in both variables. The number of required integrals can be reduced using the parity property of Gegenbauer polynomials
\begin{equation}
C_{ l }^{ (\alpha) } \! \left( - z \right) = \left( - 1 \right)^{ l } C_{ l }^{ (\alpha) } \! \left( z \right) \! .
\label{gegen_symmetry}
\end{equation}
For both kernels in Eqs.~(\ref{eq:hat_kernel_convo_general}) and (\ref{eq:plus_kernel_convo_general}), we have
\begin{alignat}{1}
  \mathcal{ H }_{ 1 2 } \! \left( j, k, m, n \right)
& = \mathcal{ H }_{ 1 2 } \! \left( m , k, j, n \right) \! ,
\label{eq:hatplus_kernel_12_wsymmetry} \\
  \mathcal{ H }_{ 1 2 } \! \left( j, k, m, n \right)
& = 0 , \quad k + n = 2 l + 1, \, l \in \mathbb{ N },
\label{eq:hatplus_kernel_12_tsymmetry} \\
\mathcal{ H }_{ 1 3 } \! \left( j, k, m, n \right)
& = \left( - 1 \right)^{ k + n } \mathcal{ H }_{ 2 3 } \! \left( j, n, m, k \right) \! ,
\label{eq:hatplus_kernel_13_tsymmetry}
\end{alignat}
which reduces the total number of integrals to be evaluated by almost a factor of eight. Although the approach looks simple on the surface, the informed reader will not be surprised that computing the full set of kernel matrices requires on the order of days for a single value of $ \xi $. These extremely long computational times are due to the four-dimensional integrals of rapidly oscillating functions, which prove challenging for standard Monte Carlo integration routines. However, once computed, this truncated basis can be  reused efficiently to evolve many different models, even if their  behavior near the boundary does not strictly match the weight functions of the polynomials\footnote{The precomputed kernel tables used in this work are available as supplementary material.}.

\begin{figure}[ht]
\centering
\includegraphics[width=0.6\textwidth]{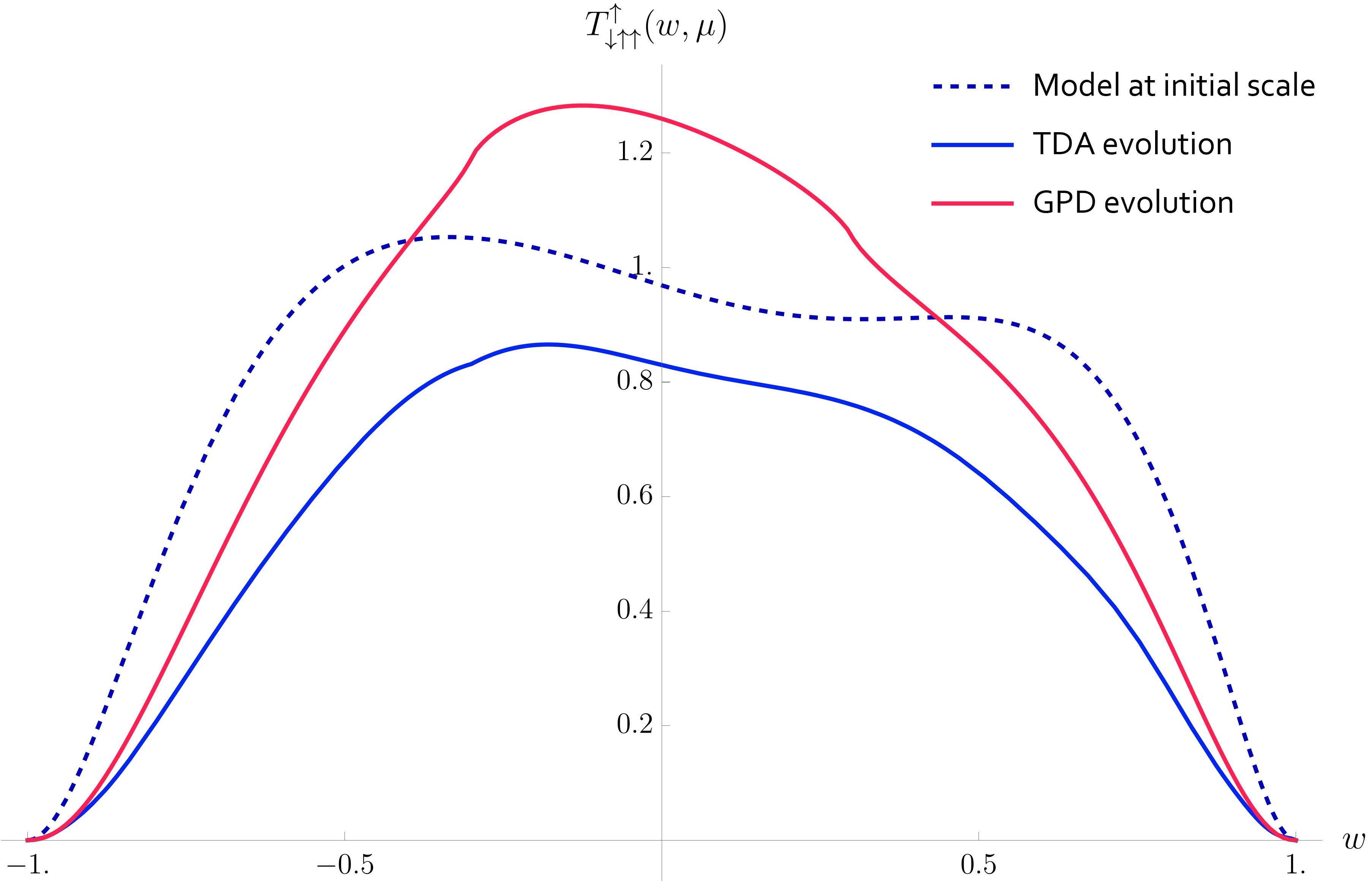}
\caption{Comparison between the twist-two and twist-three evolution of the TDA $ T^{ \uparrow }_{ \downarrow \uparrow \uparrow} \! \left( \mu \right) $ along the line $ x_{ 2 } = 0 $, corresponding to $ v = \left( \xi - w \right) / 2 $. The dashed blue line shows the input TDA model at the initial scale $ \mu_{ I } = 1 \, \text{GeV} $, while the solid blue and solid red curves show the results evolved to the final scale $ \mu_{ F } = \sqrt{ 10 } \, \text{GeV} $ using the full twist-three TDA kernel and the twist-two evolution kernel, respectively.
}
\label{fig:twist2_vs_twist3_evo}
\end{figure}

In Fig.~\ref{fig:T_UP_downupup_toy}, we show the three-dimensional plots for the model at skewness $ \xi = 0.3 $. The left panel shows the model at the initial scale $ \mu_{ I } = 1 \, \text{GeV} $, while the right panel presents the result of its evolution to the scale $ \mu_{ F } = \sqrt{ 10 } \, \text{GeV} $.
As discussed in Sec.~\ref{subsec:limiting_cases}, the qualitative features of the evolution do not change significantly across moderate values of $\xi$, whereas appreciable modifications occur near the endpoints, especially toward $\xi = 0$, where the ERBL region becomes vanishingly small and a divergent behavior appears at the origin, similar in nature to that observed for twist-three PDFs.
Even in the case $ \xi = 0 $, the evolution of TDAs is not equal to the evolution of canonical twist-three PDFs, because the latter are defined in terms of quark--gluon--quark matrix elements whose evolution has slightly different features due to the presence of the gluon. The general behavior is nevertheless similar.
Although the choice of the initial model determines the specifics of the shape after evolution, it has far less impact on the qualitative pattern of the induced changes. Specifically, after evolution the overall distribution is always suppressed preserving a more pronounced maximum around the origin. This contrasts to what would happen with twist-two evolution.
To highlight the differences between twist-three and twist-two evolution, in Fig.~\ref{fig:twist2_vs_twist3_evo} we compare the full twist-three TDA evolution of the model against standard twist-two evolution. Since twist-two evolution  requires one-dimensional distributions, we focus on the line defined by $ x_{ 2 } = 0 $, which, for the selected helicity channel,  provides an approximation to an unpolarized nonsinglet twist-two GPD channel. The nonsinglet nature is dictated by the different flavors of the two quarks whose momentum fractions are kept nonzero, specifically one up quark and one down quark for the proton. Even though the helicities of these two quarks are opposite, which might naively suggest a transversely polarized channel, the TDA is defined exclusively in terms of adjoint fields, whereas the GPD involves one field and one adjoint field, effectively flipping one of the helicities.
A similar approximation has been used in other areas of QCD phenomenology, specifically in early studies of the evolution of the Qiu--Sterman function~\cite{Kang:2008ey, Zhou:2008mz, Vogelsang:2009pj, Braun:2009mi, Kang:2012em, Schafer:2012ra, Echevarria:2020hpy, Bacchetta:2020gko}.
As is evident from Fig.~\ref{fig:twist2_vs_twist3_evo}, such an approximation is neither quantitatively nor qualitatively correct. The main reason is that twist-two evolution in the nonsinglet sector is constrained by the valence-number sum rule, which fixes the value of the integral of the distribution independently from the scale. Therefore, twist-two evolution can only ``squeeze'' the distribution toward the origin without changing its normalization. At twist-three, by contrast, no such scale-independent constraint exists, and the change of the distribution along a given line both affects and is affected by its values outside that line. The general effect is an overall suppression of the magnitude of the distribution, while maintaining a broad maximum near the origin.
While the effects of the evolution are not extremely strong, they can become significant for phenomenological studies whenever the range of scales accessible by experiments spans a few units of GeV.

\section{Conclusions}
\label{sec:conclusions}

We have implemented the one-loop scale evolution of twist-three TDAs, which represent the nonperturbative partonic distributions entering the factorized description of exclusive reactions in  backward kinematics. With three active quarks, the support of TDAs in momentum-fraction space is an irregular hexagon parametrized by a skewness variable, further divided into subregions with different physical interpretation. A discretization of the TDAs on a grid over this support is a challenging numerical problem, further complicated by the requirement for an accurate interpolation of denser grids near the boundaries of the subregions. To bypass these difficulties, we expanded the TDAs in a basis of orthonormal polynomials, isolating the momentum-fraction dependence within the basis functions while encoding the scale dependence in the expansion coefficients. This reformulates the integro-differential evolution equation into a  system of coupled ordinary differential equations, transferring the original numerical complexity into precomputing the projection of the evolution kernels onto the polynomial basis. Within this framework, the number of integrals to evaluate depends on the  truncation order of the expansion rather than the resolution of a grid. These integrals must be evaluated via Monte Carlo methods, which is the main limiting factor in terms of computational time and numerical accuracy.  Despite these limitations, finding an effective basis for a given model is straightforward, since we can match the weight function of the polynomials with the vanishing behavior of the TDA near the boundary of its support.
Moreover, once computed, the matrix elements of the evolution kernels can be reused to evolve any model that can be effectively approximated with the same polynomial basis.
We tested our framework at moderate skewness on a toy model designed to capture the qualitative features of realistic TDAs. Our results show that leading-order twist-three evolution induces an overall suppression of the distribution accompanied by a less pronounced enhancement near the origin, unlike a naive approximation based on twist-two nonsinglet GPD evolution, which preserves the valence-number normalization. We also discussed the limitations of the polynomial approach at very small skewness, where the shrinking of the ERBL region gives rise to a singular behavior near the origin that requires dedicated methods to be handled. To facilitate phenomenological applications, the precomputed kernel tables generated in this  work are made available as supplementary material. Given the growing experimental program on backward exclusive reactions at Jefferson Lab and future opportunities at the Electron-Ion Collider (EIC), we expect this framework to provide a useful tool to study the impact of new data on the determination of the TDAs.

\begin{appendix}

\section{Integrals for the evolution kernel matrix}
\label{sec:tda_evo_kernel_matrix_integrals}

We present the explicit expressions for the integrals required to evaluate the  matrix elements in Eq.~(\ref{eq:kernel_matrix_rep}) of the  evolution kernel~(\ref{eq:octet_evo_kernel}), where the actions of the kernels $ \widehat{ \mathcal{ H } } , \mathcal{ H }^{ + } $ are given by Eqs.~(\ref{eq:hat_kernel_convo_general}) and (\ref{eq:plus_kernel_convo_general}), respectively. Each matrix element combines the integration over the convolution variable in Eq.~(\ref{eq:mod_constrained_integration_general}) with the integration over the parton momentum fractions in Eq.~(\ref{eq:constrained_integration_general_vs_wt_integration}). After enforcing the constraint from the Dirac delta function, the general form of the integrals is 
\begin{equation}
\int_{ x_{ m } }^{ x_{ M } } \! d x \int_{ X_{ m } \left( x \right) }^{ X_{ M } \left( x \right) } \! d X \int_{ x_{ m }' \left( x, X \right) }^{ x_{ M }' \left( x, X \right) } \! d x' f \! \left( x_{ a }, x_{ b }, x_{ a }', x_{ b }' \right) \! , \qquad y_{ m } \leq y_{ M }, \quad y = x, X, x',
\label{eq:full_constrained_integration_general_form}
\end{equation}
where $ \left( x, X \right) $ is either $ \left( x_{ a }, x_{ b } \right) $ or $ \left( x_{ b }, x_{ a } \right)$  and  $ x' $ is either $ x_{ a }' $ or $ x_{ b }' $. For $ \widehat{ \mathcal{ H } } $, the integrand functions are 
\begin{alignat}{1}
  \hat{ f }_{ I a b; j k m n } \! \left( x_{ a }, x_{ b }, x_{ a }', x_{ b }' \right) ={}
& F_{ j } \! \left( w \! \left( x_{ a }, x_{ b } \right) \right) G_{ k } \! \left( t \! \left( x_{ a }, x_{ b } \right) \right) \frac{ x_{ a } }{ x_{ a }' \left( x_{ a }' - x_{ a } \right) } \nonumber \\
& \times \left( F_{ m } \! \left( w \! \left( x_{ a }, x_{ b } \right) \right) G_{ n } \! \left( t \! \left( x_{ a }, x_{ b } \right) \right) - F_{ m } \! \left( w \! \left( x_{ a }', x_{ b }' \right) \right) G_{ n } \! \left( t \! \left( x_{ a }', x_{ b }' \right) \right) \right) \! , \nonumber \\
  \hat{ f }_{ II a b; j k m n } \! \left( x_{ a }, x_{ b }, x_{ a }', x_{ b }' \right) ={}
& F_{ j } \! \left( w \! \left( x_{ a }, x_{ b } \right) \right) G_{ k } \! \left( t \! \left( x_{ a }, x_{ b } \right) \right) \frac{ x_{ b } }{ x_{ b }' \left( x_{ b }' - x_{ b } \right) } \nonumber \\
& \times \left( F_{ m } \! \left( w \! \left( x_{ a }, x_{ b } \right) \right) G_{ n } \! \left( t \! \left( x_{ a }, x_{ b } \right) \right) - F_{ m } \! \left( w \! \left( x_{ a }', x_{ b }' \right) \right) G_{ n } \! \left( t \! \left( x_{ a }', x_{ b }' \right) \right) \right) \! .
\label{eq:hat_kernel_matrix_integrands}
\end{alignat}
For $ \widehat{ \mathcal{ H } } $, we also have the integral over the complementary domain of the convolution variable, with integrand
\begin{equation}
\hat{ f }^{ c }_{ a b; j k m n } \! \left( x_{ a }, x_{ b } \right) = F_{ j } \! \left( w \! \left( x_{ a }, x_{ b } \right) \right) G_{ k } \! \left( t \! \left( x_{ a }, x_{ b } \right) \right) \! .
\label{eq:hat_kernel_matrix_complementary_integrands}
\end{equation}
For $ \mathcal{ H }^{ + } $, the integrand functions are
\begin{alignat}{1}
  f^{ + }_{ I a b; j k m n } \! \left( x_{ a }, x_{ b }, x_{ a }', x_{ b }' \right) ={}
& F_{ j } \! \left( w \! \left( x_{ a }, x_{ b } \right) \right) G_{ k } \! \left( t \! \left( x_{ a }, x_{ b } \right) \right) \frac{ x_{ a } }{ x_{ a }' \left( x_{ a } + x_{ b } \right) } F_{ m } \! \left( w \! \left( x_{ a }', x_{ b }' \right) \right) G_{ n } \! \left( t \! \left( x_{ a }', x_{ b }' \right) \right) \! , \nonumber \\
  f^{ + }_{ II a b; j k m n } \! \left( x_{ a }, x_{ b }, x_{ a }', x_{ b }' \right) ={}
& F_{ j } \! \left( w \! \left( x_{ a }, x_{ b } \right) \right) G_{ k } \! \left( t \! \left( x_{ a }, x_{ b } \right) \right) \frac{ x_{ b } }{ x_{ b }' \left( x_{ a } + x_{ b } \right) } F_{ m } \! \left( w \! \left( x_{ a }', x_{ b }' \right) \right) G_{ n } \! \left( t \! \left( x_{ a }', x_{ b }' \right) \right) \! , \nonumber \\
  f^{ + }_{ III a b; j k m n } \! \left( x_{ a }, x_{ b }, x_{ a }', x_{ b }' \right) ={}
& F_{ j } \! \left( w \! \left( x_{ a }, x_{ b } \right) \right) G_{ k } \! \left( t \! \left( x_{ a }, x_{ b } \right) \right) \frac{ x_{ a }' - x_{ a } }{ x_{ a }' x_{ b }' } F_{ m } \! \left( w \! \left( x_{ a }', x_{ b }' \right) \right) G_{ n } \! \left( t \! \left( x_{ a }', x_{ b }' \right) \right) \! , \nonumber \\
  f^{ + }_{ IV a b; j k m n } \! \left( x_{ a }, x_{ b }, x_{ a }', x_{ b }' \right) ={}
& F_{ j } \! \left( w \! \left( x_{ a }, x_{ b } \right) \right) G_{ k } \! \left( t \! \left( x_{ a }, x_{ b } \right) \right) \frac{ x_{ b }' - x_{ b } }{ x_{ a }' x_{ b }' } F_{ m } \! \left( w \! \left( x_{ a }', x_{ b }' \right) \right) G_{ n } \! \left( t \! \left( x_{ a }', x_{ b }' \right) \right) \! .
\label{eq:plus_kernel_matrix_integrands}
\end{alignat}
To implement the integrations numerically, we map the domains onto the unit cube $ \left[ 0, 1 \right]^{ 3 } $ using the change of variables
\begin{equation}
\left\{ \begin{array}{@{}r@{}l@{}}
          q ={}
         & \dfrac{ x - x_{ m } }{ x_{ M } - x_{ m } } \\[0.5cm]
          r ={}
         & \dfrac{ X - X_{ m } \! \left( x \right) }{ X_{ M } \! \left( x \right) - X_{ m } \! \left( x \right) } \\[0.5cm]
          s ={}
         & \dfrac{ x' - x_{ m }' \! \left( x, X \right) }{ x_{ M }' \! \left( x, X \right) - X_{ m }' \! \left( x, X \right) }
        \end{array} \right. .
\label{eq:standardizing_change_of_variables}
\end{equation}

The matrix for $ \widehat{ \mathcal{ H } } $ is given by
\begin{equation}
\widehat{ \mathcal{ H } }_{ a b; j k m n } = \hat{ \mathcal{ K } }_{ a b; j k m n } + \hat{ \mathcal{ L } }_{ a b; j k m n } ,
\label{eq:hat_kernel_matrix_decomposition}
\end{equation}
where
\begin{alignat}{1}
& \hat{ \mathcal{ K } }_{ a b; j k m n } \nonumber \\
  ={}
& \left( 1 + \xi \right)^{ 2 } \left( 1 - \xi \right) \int_{ 0 }^{ 1 } \! d q \left( 1 - q \right) \int_{ 0 }^{ 1 } \! d r \int_{ 0 }^{ 1 } \! d s \nonumber \\
& \times \hat{ f }_{ I } \! \left( \left( 1 + \xi \right) q, \left( 1 - \xi \right) r + 2 \xi - \left( 1 + \xi \right) q, \left( 1 + \xi \right) \left( 1 - q \right) s + \left( 1 + \xi \right) q, \left( 1 - \xi \right) r + 2 \xi - \left( 1 + \xi \right) q - \left( 1 + \xi \right) \left( 1 - q \right) s \right) \nonumber \\
  +{}
& \left( 1 + \xi \right)^{ 3 } \int_{ 0 }^{ 1 } \! d q \left( 1 - q \right)^{ 2 } \int_{ 0 }^{ 1 } \! d r r \int_{ 0 }^{ 1 } \! d s \nonumber \\
& \times \hat{ f }_{ I } \! \left( \left( 1 + \xi \right) q, \left( 1 + \xi \right) \left( 1 - q \right) r - 1 + \xi , \left( 1 + \xi \right) \left( 1 - q \right) r s + \left( 1 + \xi \right) q, \left( 1 + \xi \right) \left( 1 - q \right) r \left( 1 - s \right) - 1 + \xi \right) \! \nonumber \\
  -{}
& \left( 1 - \xi \right)^{ 3 } \int_{ 0 }^{ 1 } \! d q q^{ 2 } \int_{ 0 }^{ 1 } \! d r \left( 1 - r \right) \int_{ 0 }^{ 1 } \! d s \nonumber \\
& \times \hat{ f }_{ I } \! \left( \left( 1 - \xi \right) q - 1 + \xi , \left( 1 - \xi \right) q \left( r - 1 \right) + 1 + \xi , \left( 1 - \xi \right) q \left( 1 - r \right) s + \left( 1 - \xi \right) q r - 1 + \xi , \left( 1 - \xi \right) q \left( r - 1 \right) s + 1 + \xi \right) \nonumber \\
  -{}
& \left( 1 - \xi \right)^{ 2 } \left( 1 + \xi \right) \int_{ 0 }^{ 1 } \! d q q \int_{ 0 }^{ 1 } \! d r \int_{ 0 }^{ 1 } \! d s \nonumber \\
& \times \hat{ f }_{ I } \! \left( \left( 1 - \xi \right) q - 1 + \xi , \left( 1 + \xi \right) r - \left( 1 - \xi \right) q, \left( 1 - \xi \right) q s - 1 + \xi , \left( 1 + \xi \right) r - \left( 1 - \xi \right) q s \right) \nonumber \\
  +{}
& \left( 1 + \xi \right)^{ 2 } \left( 1 - \xi \right) \int_{ 0 }^{ 1 } \! d q \left( 1 - q \right) \int_{ 0 }^{ 1 } \! d r \int_{ 0 }^{ 1 } \! d s \nonumber \\
& \times \hat{ f }_{ II } \! \left( \left( 1 - \xi \right) r + 2 \xi - \left( 1 + \xi \right) q, \left( 1 + \xi \right) q, \left( 1 - \xi \right) r + 2 \xi - \left( 1 + \xi \right) q - \left( 1 + \xi \right) \left( 1 - q \right) s, \left( 1 + \xi \right) \left( 1 - q \right) s + \left( 1 + \xi \right) q \right) \nonumber \\
  +{}
& \left( 1 + \xi \right)^{ 3 } \int_{ 0 }^{ 1 } \! d q \left( 1 - q \right)^{ 2 } \int_{ 0 }^{ 1 } \! d r r \int_{ 0 }^{ 1 } \! d s \nonumber \\
& \times \hat{ f }_{ II } \! \left( \left( 1 + \xi \right) \left( 1 - q \right) r - 1 + \xi , \left( 1 + \xi \right) q, \left( 1 + \xi \right) \left( 1 - q \right) r \left( 1 - s \right) - 1 + \xi , \left( 1 + \xi \right) \left( 1 - q \right) r s + \left( 1 + \xi \right) q \right) \nonumber \\
  -{}
& \left( 1 - \xi \right)^{ 3 } \int_{ 0 }^{ 1 } \! d q q^{ 2 } \int_{ 0 }^{ 1 } \! d r \left( 1 - r \right) \int_{ 0 }^{ 1 } \! d s \nonumber \\
& \times \hat{ f }_{ II } \! \left( \left( 1 - \xi \right) q \left( r - 1 \right) + 1 + \xi , \left( 1 - \xi \right) q - 1 + \xi , \left( 1 - \xi \right) q \left( r - 1 \right) s + 1 + \xi , \left( 1 - \xi \right) q \left( 1 - r \right) s + \left( 1 - \xi \right) q r - 1 + \xi \right) \nonumber \\
  -{}
& \left( 1 - \xi \right)^{ 2 } \left( 1 + \xi \right) \int_{ 0 }^{ 1 } \! d q q \int_{ 0 }^{ 1 } \! d r \int_{ 0 }^{ 1 } \! d s \nonumber \\
& \times \hat{ f }_{ II } \! \left( \left( 1 + \xi \right) r - \left( 1 - \xi \right) q, \left( 1 - \xi \right) q - 1 + \xi , \left( 1 + \xi \right) r - \left( 1 - \xi \right) q s, \left( 1 - \xi \right) q s - 1 + \xi \right) \! ,
\label{standardized_full_constrained_integration_hat}
\end{alignat}
and
\begin{alignat}{1}
& \hat{ \mathcal{ L } }_{ a b; j k m n } \nonumber \\
  ={}
& \left( 1 + \xi \right) \left( 1 - \xi \right) \int_{ 0 }^{ 1 } \! d q \int_{ 0 }^{ 1 } \! d r \hat{ f }^{ c } \! \left( \left( 1 + \xi \right) q, \left( 1 - \xi \right) r + 2 \xi - \left( 1 + \xi \right) q \right) \ln \! \left( \frac{ 1 }{ 1 - q } \right) \nonumber \\
  +{}
& \left( 1 + \xi \right)^{ 2 } \int_{ 0 }^{ 1 } \! d q \left( 1 - q \right) \int_{ 0 }^{ 1 } \! d r \hat{ f }^{ c } \! \left( \left( 1 + \xi \right) q, \left( 1 + \xi \right) \left( 1 - q \right) r - 1 + \xi \right) \ln \! \left( \frac{ q + r - q r }{ r - q r } \right) \nonumber \\
  -{}
& \left( 1 - \xi \right)^{ 2 } \int_{ 0 }^{ 1 } \! d q q \int_{ 0 }^{ 1 } \! d r \hat{ f }^{ c } \! \left( \left( 1 - \xi \right) q - 1 + \xi , \left( 1 - \xi \right) q \left( r - 1\right) + 1 + \xi \right) \ln \! \left( \frac{ q r - q }{ q r - 1 } \right) \nonumber \\
  -{}
& \left( 1 - \xi \right) \left( 1 + \xi \right) \int_{ 0 }^{ 1 } \! d q \int_{ 0 }^{ 1 } \! d r \hat{ f }^{ c } \! \left( \left( 1 - \xi \right) q - 1 + \xi , \left( 1 + \xi \right) r - \left( 1 - \xi \right) q \right) \ln \! \left( q \right) \nonumber \\
  +{}
& \left( 1 + \xi \right) \left( 1 - \xi \right) \int_{ 0 }^{ 1 } \! d q \int_{ 0 }^{ 1 } \! d r \hat{ f }^{ c } \! \left( \left( 1 - \xi \right) r + 2 \xi - \left( 1 + \xi \right) q, \left( 1 + \xi \right) q \right) \ln \! \left( \frac{ 1 }{ 1 - q } \right) \nonumber \\
  +{}
& \left( 1 + \xi \right)^{ 2 } \int_{ 0 }^{ 1 } \! d q \left( 1 - q \right) \int_{ 0 }^{ 1 } \! d r \hat{ f }^{ c } \! \left( \left( 1 + \xi \right) \left( 1 - q \right) r - 1 + \xi , \left( 1 + \xi \right) q \right) \ln \! \left( \frac{ q + r - q r }{ r - q r } \right) \nonumber \\
  -{}
& \left( 1 - \xi \right)^{ 2 } \int_{ 0 }^{ 1 } \! d q q \int_{ 0 }^{ 1 } \! d r \hat{ f }^{ c } \! \left( \left( 1 - \xi \right) q \left( r - 1\right) + 1 + \xi , \left( 1 - \xi \right) q - 1 + \xi \right) \ln \! \left( \frac{ q r - q }{ q r - 1 } \right) \nonumber \\
  -{}
& \left( 1 - \xi \right) \left( 1 + \xi \right) \int_{ 0 }^{ 1 } \! d q \int_{ 0 }^{ 1 } \! d r \hat{ f }^{ c } \! \left( \left( 1 + \xi \right) r - \left( 1 - \xi \right) q, \left( 1 - \xi \right) q - 1 + \xi \right) \ln \! \left( q \right) \! .
\label{standardized_threshold_log_hat}
\end{alignat}

The matrix for $ \mathcal{ H }^{ + } $ is given by
\begin{alignat}{1}
& \mathcal{ H }^{ + }_{ a b; j k m n } \nonumber \\
  ={}
& 2 \xi \left( 1 - \xi \right) \int_{ 0 }^{ 1 } \! d q \left( 1 + \xi - 2 \xi q \right) \int_{ 0 }^{ 1 } \! d r \int_{ 0 }^{ 1 } \! d s \nonumber \\
& \times f^{ + }_{ I } \! \left( 2 \xi q, \left( 1 - \xi \right) r + 2 \xi \left( 1 - q \right) \! , \left( 1 + \xi - 2 \xi q \right) s + 2 \xi q, \left( 1 - \xi \right) r + 2 \xi \left( 1 - q \right) - \left( 1 + \xi - 2 \xi q \right) s \right) \nonumber \\
  +{}
& \left( 1 - \xi \right)^{ 3 } \int_{ 0 }^{ 1 } \! d q \left( 1 - q \right)^{ 2 } \int_{ 0 }^{ 1 } \! d r \int_{ 0 }^{ 1 } \! d s \nonumber \\
& \times f^{ + }_{ I } \! \left( \left( 1 - \xi \right) q + 2 \xi , \left( 1 - \xi \right) \left( 1 - q \right) r, \left( 1 - \xi \right) \left( 1 - q \right) s + \left( 1 - \xi \right) q + 2 \xi, \left( 1 - \xi \right) \left( 1 - q \right) \left( r - s \right) \right) \nonumber \\
  +{}
& \left( 2 \xi \right)^{ 2 } \int_{ 0 }^{ 1 } \! d q \left( 1 - q \right) \int_{ 0 }^{ 1 } \! d r \left( 1 - \xi + 2 \xi \left( 1 - q \right) r \right) \int_{ 0 }^{ 1 } \! d s \nonumber \\
& \times f^{ + }_{ I } \! \left( 2 \xi q, 2 \xi \left( 1 - q \right) r, \left( 1 - \xi + 2 \xi \left( 1 - q \right) r \right) s + 2 \xi q, 2 \xi \left( 1 - q \right) r - \left( 1 - \xi + 2 \xi \left( 1 - q \right) r \right) s \right) \nonumber \\
  -{}
& \left( 1 - \xi \right)^{ 3 } \int_{ 0 }^{ 1 } \! d q q^{ 2 } \int_{ 0 }^{ 1 } \! d r \int_{ 0 }^{ 1 } \! d s \nonumber \\
& \times f^{ + }_{ I } \! \left( \left( 1 - \xi \right) q - 1 + \xi , \left( 1 - \xi \right) q \left( r - 1 \right) \! , \left( 1 - \xi \right) q s - 1 + \xi, \left( 1 - \xi \right) q \left( r - s \right) \right) \nonumber \\
  +{}
& 2 \xi \left( 1 - \xi \right) \int_{ 0 }^{ 1 } \! d q \left( 1 + \xi - 2 \xi q \right) \int_{ 0 }^{ 1 } \! d r \int_{ 0 }^{ 1 } \! d s \nonumber \\
& \times f^{ + }_{ II } \! \left( \left( 1 - \xi \right) r + 2 \xi \left( 1 - q \right) \! , 2 \xi q, \left( 1 - \xi \right) r + 2 \xi \left( 1 - q \right) - \left( 1 + \xi - 2 \xi q \right) s, \left( 1 + \xi - 2 \xi q \right) s + 2 \xi q \right) \nonumber \\
  +{}
& \left( 1 - \xi \right)^{ 3 } \int_{ 0 }^{ 1 } \! d q \left( 1 - q \right)^{ 2 } \int_{ 0 }^{ 1 } \! d r \int_{ 0 }^{ 1 } \! d s \nonumber \\
& \times f^{ + }_{ II } \! \left( \left( 1 - \xi \right) \left( 1 - q \right) r, \left( 1 - \xi \right) q + 2 \xi , \left( 1 - \xi \right) \left( 1 - q \right) \left( r - s \right) \! , \left( 1 - \xi \right) \left( 1 - q \right) s + \left( 1 - \xi \right) q + 2 \xi \right) \nonumber \\
  +{}
& \left( 2 \xi \right)^{ 2 } \int_{ 0 }^{ 1 } \! d q \left( 1 - q \right) \int_{ 0 }^{ 1 } \! d r \left( 1 - \xi + 2 \xi \left( 1 - q \right) r \right) \int_{ 0 }^{ 1 } \! d s \nonumber \\
& \times f^{ + }_{ II } \! \left( 2 \xi \left( 1 - q \right) r, 2 \xi q, 2 \xi \left( 1 - q \right) r - \left( 1 - \xi + 2 \xi \left( 1 - q \right) r \right) s, \left( 1 - \xi + 2 \xi \left( 1 - q \right) r \right) s + 2 \xi q \right) \nonumber \\
  -{}
& \left( 1 - \xi \right)^{ 3 } \int_{ 0 }^{ 1 } \! d q q^{ 2 } \int_{ 0 }^{ 1 } \! d r \int_{ 0 }^{ 1 } \! d s \nonumber \\
& \times f^{ + }_{ II } \! \left( \left( 1 - \xi \right) q \left( r - 1 \right) \! , \left( 1 - \xi \right) q - 1 + \xi , \left( 1 - \xi \right) q \left( r - s \right) \! , \left( 1 - \xi \right) q s - 1 + \xi \right) \nonumber \\
  +{}
& \left( 1 - \xi \right)^{ 3 } \int_{ 0 }^{ 1 } \! d q q^{ 2 } \int_{ 0 }^{ 1 } \! d r \left( 1 - r \right) \int_{ 0 }^{ 1 } \! d s \nonumber \\
& \times f^{ + }_{ III } \! \left( \left( 1 - \xi \right) q - 1 + \xi , \left( 1 - \xi \right) q \left( r - 1 \right) + 1 + \xi , \left( 1 - \xi \right) q \left( 1 - r \right) s - 1 + \xi + \left( 1 - \xi \right) q r, \left( 1 - \xi \right) q \left( r - 1 \right) s + 1 + \xi \right) \nonumber \\
  +{}
& \left( - \left( 1 - \xi \right)^{ 3 } \int_{ 0 }^{ 1 } \! d q q^{ 2 } \int_{ 0 }^{ 1 } \! d r \int_{ 0 }^{ 1 } \! d s  + \left( 1 - \xi \right)^{ 2 } \left( 1 + \xi \right) \int_{ 0 }^{ 1 } \! d q q \int_{ 0 }^{ 1 } \! d r \int_{ 0 }^{ 1 } \! d s \right) \nonumber \\
& \times f^{ + }_{ III } \! \left( \left( 1 - \xi \right) q - 1 + \xi , \left( 1 + \xi - \left( 1 - \xi \right) q \right) r, \left( 1 - \xi \right) q s - 1 + \xi , \left( 1 - \xi \right) q \left( 1 - r - s \right) + \left( 1 + \xi \right) r \right) \nonumber \\
  +{}
& \left( 1 - \xi \right)^{ 3 } \int_{ 0 }^{ 1 } \! d q q^{ 2 } \int_{ 0 }^{ 1 } \! d r \left( 1 - r \right) \int_{ 0 }^{ 1 } \! d s \nonumber \\
& \times f^{ + }_{ IV } \! \left( \left( 1 - \xi \right) q \left( r - 1 \right) + 1 + \xi , \left( 1 - \xi \right) q - 1 + \xi , \left( 1 - \xi \right) q \left( r - 1 \right) s + 1 + \xi , \left( 1 - \xi \right) q \left( 1 - r \right) s - 1 + \xi + \left( 1 - \xi \right) q r \right) \nonumber \\
  +{}
& \left( - \left( 1 - \xi \right)^{ 3 } \int_{ 0 }^{ 1 } \! d q q^{ 2 } \int_{ 0 }^{ 1 } \! d r \int_{ 0 }^{ 1 } \! d s  + \left( 1 - \xi \right)^{ 2 } \left( 1 + \xi \right) \int_{ 0 }^{ 1 } \! d q q \int_{ 0 }^{ 1 } \! d r \int_{ 0 }^{ 1 } \! d s \right) \nonumber \\
& \times f^{ + }_{ IV } \! \left( \left( 1 + \xi - \left( 1 - \xi \right) q \right) r, \left( 1 - \xi \right) q - 1 + \xi , \left( 1 - \xi \right) q \left( 1 - r - s \right) + \left( 1 + \xi \right) r, \left( 1 - \xi \right) q s - 1 + \xi \right) \! .
\label{standardized_full_constrained_integration_plus}
\end{alignat}

\end{appendix}

\bibliography{tda_evo_biblio}

\end{document}